\documentclass[preprint,11pt,a4paper,authoryear]{elsarticle}
\usepackage{lmodern}

\usepackage{amsmath,amssymb,amsfonts,bm,mathtools}
\usepackage{booktabs,array}
\usepackage{graphicx,subcaption,float}
\usepackage{placeins}
\usepackage{algorithm}
\usepackage{algpseudocode}
\usepackage{xcolor}
\usepackage{microtype}
\usepackage{hyperref}
\usepackage[nameinlink,noabbrev,capitalize]{cleveref}
\usepackage{caption}

\definecolor{LinkBlue}{RGB}{22,77,122}
\hypersetup{
  colorlinks=true,
  linkcolor=LinkBlue,
  citecolor=LinkBlue,
  urlcolor=LinkBlue,
  pdfauthor={Wenjing Li, Feng Xu, Xiaoqiang Wang, Mahendra Mariadassou},
  pdftitle={Hidden Markov multivariate Poisson-lognormal regression for multi-site count time series with an application to regional ozone regimes}
}

\allowdisplaybreaks[2]

\newcommand{\R}{\mathbb R}
\newcommand{\E}{\mathbb E}
\newcommand{\I}{\mathbb I}
\newcommand{\Var}{\operatorname{Var}}
\newcommand{\Cov}{\operatorname{Cov}}
\newcommand{\diag}{\operatorname{diag}}
\newcommand{\tr}{\operatorname{tr}}
\newcommand{\KL}{\operatorname{KL}}
\newcommand{\Pois}{\operatorname{Poisson}}
\newcommand{\Normal}{\mathcal N}
\newcommand{\vELBO}{\mathcal F}
\newcommand{\localELBO}{\mathcal L}
\newcommand{\Had}{\circ}

\journal{Computational Statistics \& Data Analysis}

\begin{document}

\begin{frontmatter}

\title{Hidden Markov multivariate Poisson-lognormal regression for multi-site count time series with an application to regional ozone regimes}

\author[aff1]{Wenjing Li}

\author[aff1]{Feng Xu}

\author[aff1]{Xiaoqiang Wang\corref{cor1}}
\ead{xiaoqiang.wang@sdu.edu.cn}

\author[aff2]{Mahendra Mariadassou}

\cortext[cor1]{Corresponding author.}

\affiliation[aff1]{organization={School of Mathematics and Statistics, Shandong University},
			postcode={264209},
            city={Weihai},
            country={China}}

\affiliation[aff2]{organization={Universit\'e Paris-Saclay, INRAE, MaIAGE},
            postcode={78350},
            city={Jouy-en-Josas},
            country={France}}

\begin{abstract}
Multi-site count time series often exhibit overdispersion, temporal dependence, contemporaneous dependence, and heterogeneous covariate associations across latent regimes. Motivated by regional ozone dynamics, we propose a hidden Markov multivariate Poisson-lognormal (MPLN) regression model that jointly accommodates these features. A shared latent Markov chain governs temporal regime dynamics, while state-specific regression coefficients, latent mean vectors, and covariance matrices characterize heterogeneous covariate relationships and multivariate dependence. We develop a structured variational expectation-maximization algorithm that combines full-covariance local Gaussian approximations with forward--backward recursions through variational emission weights, enabling deterministic parameter estimation and joint state-sequence inference. Simulation studies demonstrate accurate parameter recovery, with mean state-decoding accuracies of approximately 96\% and 90\% under strong and weak mean separation, respectively, in the core recovery experiment. Comparisons with six competing hidden Markov regression models demonstrate improved state-decoding accuracy across six simulation scenarios, with the largest gains under weak mean separation and strong positive latent correlations. Controlled experiments further demonstrate the contribution of state-specific contemporaneous dependence to state identification. The evidence lower bound (ELBO)-based Bayesian information criterion consistently recovers the generating number of states in the model-selection experiments. An application to hourly updated ozone concentrations from three cities in the Yangtze River Delta reveals distinct regional regimes, using MPLN as a working distribution for integer-valued concentration measurements. The fitted three-state model identifies the strongest negative association with nitrogen dioxide in the low regime, the greatest temporal persistence in the high regime, and the weakest cross-city correlations in the medium regime.
\end{abstract}


\end{frontmatter}

\section{Introduction}
\label{sec:introduction}

Ground-level ozone (O$_3$) is a major air pollutant with well-documented adverse effects on human health. Recent evidence indicates positive associations between short-term ozone exposure and total, cardiovascular, and respiratory mortality \citep{JiaEtAl2026}. Severe surface ozone pollution in China has also been documented from a global perspective \citep{LuEtAl2018}. In the Yangtze River Delta, ozone variability is influenced by meteorological conditions and both local and non-local emissions \citep{HuEtAl2025}. Neighboring cities may therefore exhibit coordinated temporal variation, while their associations with co-monitored pollutants may differ across pollution regimes. Understanding regional ozone dynamics requires a statistical framework that jointly characterizes concentration levels, temporal persistence, pollutant associations, and cross-city dependence.

Multi-site count time series present several interconnected statistical challenges, including overdispersion, temporal dependence, contemporaneous dependence, and heterogeneous covariate associations \citep{InouyeEtAl2017,Fokianos2024}. Separate univariate models cannot directly characterize cross-component dependence, while conventional regression models with time-invariant coefficients may overlook changes in covariate associations across latent regimes. Incorporating state-specific regression structures into multivariate time-series models provides a means of linking regime identification with the characterization of heterogeneous covariate relationships.

The multivariate Poisson-lognormal (MPLN) distribution provides a flexible framework for modeling overdispersed count data and both positive and negative contemporaneous dependence through a latent Gaussian vector on the log-intensity scale \citep{AitchisonHo1989,InouyeEtAl2017}. It has been applied to dimension reduction \citep{ChiquetEtAl2018}, network estimation \citep{ChiquetEtAl2019,GeLi2026}, clustering \citep{SubediBrowne2020}, and regression modeling \citep{ChiquetEtAl2021}. Incorporating covariates into the log-intensity structure further allows conditional means, variances, and covariances to vary with observed predictors. These properties make MPLN particularly suitable for characterizing heterogeneous multivariate count responses.

Existing approaches to count time series include Poisson autoregressive models, multivariate count time-series models, vector Poisson-lognormal additive models, and latent Gaussian dynamic-factor models \citep{FokianosRahbekTjostheim2009,Fokianos2024,ChoEtAl2022,KimEtAl2026}. Hidden Markov models (HMMs) provide a complementary framework for describing persistence and transitions between recurring latent regimes \citep{Rabiner1989,ZucchiniEtAl2016}, with related extensions incorporating random effects and covariates \citep{Altman2007,KirchherrEtAl2023}. Building on these developments, we formulate a hidden Markov MPLN regression model that combines a shared latent Markov chain with state-specific regression coefficients, latent mean vectors, and covariance matrices. This formulation allows both covariate associations and contemporaneous dependence structures to evolve across regimes. Moreover, differences in joint dependence structures provide additional information for distinguishing latent states when their conditional marginal distributions overlap.

Inference for the proposed model is computationally challenging because MPLN emission probabilities and the posterior moments required by a conventional expectation-maximization (EM) algorithm generally lack closed-form expressions. Drawing on variational approaches to Poisson-lognormal models \citep{ArridgeEtAl2018,ChiquetEtAl2018,ChiquetEtAl2019,SubediBrowne2020} and structured variational inference \citep{McGroryTitterington2009,WainwrightJordan2008}, we develop a structured variational EM algorithm that combines full-covariance local Gaussian approximations with forward--backward recursions through variational emission weights. The algorithm preserves the Markov dependence of the latent state sequence and facilitates joint estimation of regression coefficients, latent Gaussian parameters, and state-transition probabilities through tractable blockwise updates.

The main contributions of this study are fourfold.

First, we develop a hidden Markov MPLN regression framework for multi-site count time series, jointly accommodating overdispersion, temporal regime dynamics, contemporaneous dependence, and regime-specific covariate associations. The state-specific regression formulation extends latent regime analysis beyond response levels and dependence structures to the characterization of heterogeneous covariate relationships.

Second, we develop a structured variational EM algorithm tailored to the hierarchical model. By preserving temporal dependence in the state sequence and full covariance structures in the local Gaussian approximations, the algorithm provides a deterministic approach to joint parameter estimation and state-sequence inference without repeated Monte Carlo sampling.

Third, we systematically evaluate the proposed methodology through parameter-recovery, comparative, and model-selection experiments. Comparisons with negative binomial and Gaussian hidden Markov regression models examine the contribution of flexible emission structures to state recovery. Controlled dependence-separation experiments further investigate the discriminatory information provided by state-specific contemporaneous dependence.

Fourth, we develop interpretable regime summaries based on smoothing-weighted marginal response means, model-implied state durations, state-specific regression coefficients, and marginal correlation matrices. The regional ozone application illustrates how these summaries jointly characterize temporal persistence, heterogeneous pollutant associations, and coordinated cross-city variation.

The remainder of this paper is organized as follows. Section~\ref{sec:model} introduces the model and its statistical properties. Section~\ref{sec:inference} develops the structured variational EM algorithm and regime summaries. Section~\ref{sec:model_selection} presents the ELBO-based model-selection criteria. Section~\ref{sec:simulation} reports the simulation studies, Section~\ref{sec:empirical} presents the regional ozone application, and Section~\ref{sec:discussion} concludes with a discussion.

\section{Model}\label{sec:model}

\subsection{Hidden Markov MPLN regression}\label{subsec:model_hierarchy}

We formulate a hidden Markov MPLN regression model for multi-site count time series by combining a shared finite-state Markov chain with state-specific multivariate Poisson-lognormal emissions. The latent Markov chain characterizes temporal persistence and transitions between recurring regimes, while the latent Gaussian distribution accommodates overdispersion and contemporaneous dependence among response components. By incorporating state- and response-specific regression coefficients into the Poisson intensities, the model further allows covariate associations to vary across both latent regimes and response components. Conditional on the state sequence, the latent Gaussian vectors are independent across time, and the response components are conditionally independent given the corresponding latent Gaussian vector. Integrating out the latent Gaussian vector yields the state-specific multivariate count distribution.

Let $t=1,\ldots,T$ index equally spaced time points and $j=1,\ldots,d$ index response components. Write $\bm Y_t=(Y_{t1},\ldots,Y_{td})^\top$ for the random response vector and $\bm y_t$ for its observed value. For response $j$ at time $t$, let $\bm x_{tj}\in\R^p$ denote the covariate vector, and let $\bm X_t\in\R^{d\times p}$ have rows $\bm x_{tj}^\top$. The covariate vector contains no intercept; $o_j$ denotes the response-specific intercept. In the ozone application, the components of $\bm y_t$ are the ozone observations for the selected cities, and $\bm x_{tj}$ contains the co-monitored pollutant covariates together with a 24-hour sine--cosine pair
\[
\sin\left(\frac{2\pi h_t}{24}\right),
\qquad
\cos\left(\frac{2\pi h_t}{24}\right),
\]
where $h_t$ denotes hour of day. The harmonic pair represents diurnal variation in the regression component.

A shared latent state $C_t\in\{1,\ldots,K\}$ applies to all response components at time $t$ and follows a homogeneous first-order Markov chain,
\begin{equation}
\Pr(C_1=k)=\pi_k,\qquad
\Pr(C_t=\ell\mid C_{t-1}=k)=a_{k\ell},
\label{eq:markov}
\end{equation}
where $\bm\pi=(\pi_1,\ldots,\pi_K)^\top$ is the initial-state distribution and $\bm A=(a_{k\ell})_{K\times K}$ is the transition matrix. The probabilities satisfy $\pi_k\geq 0$, $\sum_{k=1}^K\pi_k=1$, $a_{k\ell}\geq 0$, and $\sum_{\ell=1}^K a_{k\ell}=1$ for each $k$.

Conditional on $C_t=k$, introduce the latent Gaussian vector $\bm Z_t\in\R^d$ and specify
\begin{align}
\bm Z_t\mid C_t=k
&\sim\Normal_d(\bm\mu_k,\bm\Sigma_k),
\label{eq:latent}\\
Y_{tj}\mid Z_{tj},C_t=k,\bm x_{tj}
&\sim\Pois(\lambda_{tjk}),\qquad
\log\lambda_{tjk}
=o_j+\bm x_{tj}^{\top}\bm\beta_{kj}+Z_{tj}.
\label{eq:observation}
\end{align}
Here $\bm\beta_{kj}\in\R^p$ is the regression coefficient vector for state $k$ and response $j$, and $\bm\mu_k$ and $\bm\Sigma_k$ are the state-specific latent mean vector and covariance matrix, respectively, with $\bm\Sigma_k$ symmetric positive definite. The harmonic coefficients are included in $\bm\beta_{kj}$ and may therefore vary across states and responses. Define
\[
\eta_{tjk}
=o_j+\bm x_{tj}^{\top}\bm\beta_{kj},
\qquad
\bm\eta_{tk}
=(\eta_{t1k},\ldots,\eta_{tdk})^\top,
\]
and collect the response-specific coefficients in
\[
\bm B_k=
\begin{pmatrix}
\bm\beta_{k1} & \cdots & \bm\beta_{kd}
\end{pmatrix}^{\top}
\in\R^{d\times p}.
\]
The parameter set is
\begin{equation}
\Theta=
\left\{
\bm\pi,\bm A,\bm o,
(\bm\mu_k,\bm\Sigma_k,\bm B_k)_{k=1}^K
\right\},
\qquad
\bm o=(o_1,\ldots,o_d)^\top.
\label{eq:theta}
\end{equation}

\begin{figure}[!htbp]
    \centering
    \includegraphics[width=0.85\textwidth]{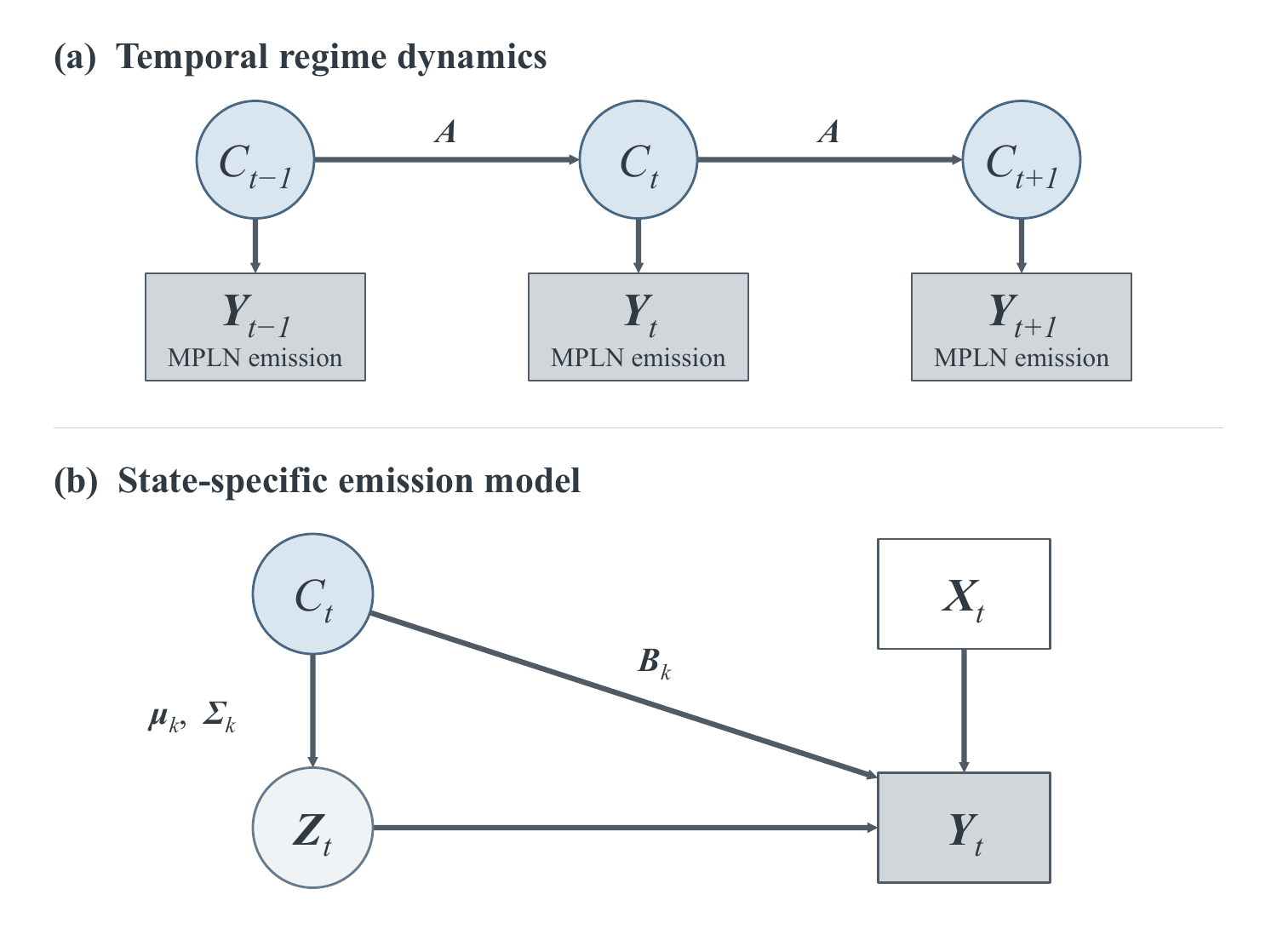}
    \caption{Graphical representation of the proposed hidden Markov MPLN regression model. (a) Temporal regime dynamics governed by a shared first-order Markov chain. (b) State-specific emission model incorporating latent Gaussian effects and covariate-dependent Poisson responses.}
    \label{fig:model_structure}
\end{figure}

\Cref{fig:model_structure} illustrates the hierarchical structure of the proposed model. Panel (a) depicts the temporal regime dynamics governed by the shared latent Markov chain, while panel (b) presents the state-specific MPLN emission model. The latent Gaussian vector accounts for extra-Poisson variation and contemporaneous dependence among response components, whereas the state-specific regression coefficients allow covariate associations to vary across regimes.

\subsection{Marginal moments conditional on the state}\label{subsec:moments}

Integrating out the latent Gaussian vector while conditioning on the state and covariates gives the marginal moments of the responses \citep{AitchisonHo1989,SubediDang2025}. Let $\nu_{tjk}$ denote the state-conditional mean:
\begin{equation}
\nu_{tjk}
=\E(Y_{tj}\mid C_t=k,\bm x_{tj})
=\exp\!\left(\eta_{tjk}+\mu_{kj}+\frac12\Sigma_{k,jj}\right).
\label{eq:obsmean}
\end{equation}
Then
\begin{align}
\Var(Y_{tj}\mid C_t=k,\bm x_{tj})
&=\nu_{tjk}+\nu_{tjk}^2\{\exp(\Sigma_{k,jj})-1\},
\label{eq:obsvar}\\
\Cov(Y_{ti},Y_{tj}\mid C_t=k,\bm X_t)
&=\nu_{tik}\nu_{tjk}\{\exp(\Sigma_{k,ij})-1\},
\quad i\ne j.
\label{eq:obscov}
\end{align}
The second term in \cref{eq:obsvar} represents the extra-Poisson component of the variance, while \cref{eq:obscov} shows that the sign of the conditional covariance is determined by the sign of $\Sigma_{k,ij}$. Through the regression structure in \cref{eq:obsmean}, the conditional variance and covariance also vary with the covariates, even within a given state. For a standardized covariate $r$, a one-standard-deviation increase multiplies the conditional mean $\nu_{tjk}$ by $\exp(\beta_{kjr})$, holding the remaining covariates and the state fixed. The state- and response-specific regression coefficients therefore provide an interpretable representation of heterogeneous covariate associations, while the latent covariance matrices characterize contemporaneous dependence.

The state-conditional marginal response distribution depends on the location parameters $o_j$ and $\mu_{kj}$ only through their sum $o_j+\mu_{kj}$. In particular, a common shift in the latent state means can be offset by an opposite shift in the response-specific intercepts. We impose a centering constraint to resolve this non-identifiability. The constraint and its corresponding reparameterization are given in \cref{eq:centerconstraint,eq:recenter}, while post-fit state labeling is described under \textit{State summaries} in \cref{subsec:postfit}.

\section{Structured variational EM}\label{sec:inference}

\subsection{Variational formulation}\label{subsec:variational_formulation}

Treating the state sequence and latent Gaussian vectors as missing data leads to an EM formulation \citep{DempsterEtAl1977}. Let $\bm C=C_{1:T}$ and $\bm Z=(\bm Z_t)_{t=1}^T$. Conditional on the covariates, the complete-data density is
\begin{equation}
\begin{aligned}
p_\Theta(\bm C,\bm Z,\bm y\mid\bm X)
={}&\pi_{C_1}
\prod_{t=2}^T a_{C_{t-1},C_t}\\
&\times\prod_{t=1}^T
\left[
\phi_d(\bm Z_t;\bm\mu_{C_t},\bm\Sigma_{C_t})
\prod_{j=1}^d
p_\Theta(y_{tj}\mid Z_{tj},C_t,\bm x_{tj})
\right].
\end{aligned}
\label{eq:joint}
\end{equation}
This factorization assumes that the latent Gaussian vectors are conditionally independent across time given the state sequence, and that the response components are conditionally independent given the corresponding latent Gaussian vector.

Up to Gaussian normalizing constants, the complete-data log-likelihood is
\begin{align}
\ell_c(\Theta)
={}&\sum_k\I(C_1=k)\log\pi_k
+\sum_{t=2}^T\sum_{k,\ell}
\I(C_{t-1}=k,C_t=\ell)\log a_{k\ell}
\notag\\
&-\frac12\sum_{t,k}\I(C_t=k)
\left[\log|\bm\Sigma_k|
+(\bm Z_t-\bm\mu_k)^\top\bm\Sigma_k^{-1}
(\bm Z_t-\bm\mu_k)\right]
\notag\\
&+\sum_{t,k,j}\I(C_t=k)
\left[y_{tj}(\eta_{tjk}+Z_{tj})
-\exp(\eta_{tjk}+Z_{tj})-\log(y_{tj}!)\right].
\label{eq:complete}
\end{align}

The main computational difficulty is the evaluation of the state-specific emission probability
\begin{equation}
b_{tk}=\int_{\R^d}
\left\{\prod_{j=1}^d
p_\Theta(y_{tj}\mid z_j,C_t=k,\bm x_{tj})\right\}
\phi_d(\bm z;\bm\mu_k,\bm\Sigma_k)
\,\mathrm d\bm z.
\label{eq:exactemission}
\end{equation}
The emission probability in \cref{eq:exactemission} involves a multidimensional integral without a closed-form expression. Exact EM also requires posterior moments such as $\E(\bm Z_t\mid\bm y_t,C_t=k,\bm X_t)$, $\E(\bm Z_t\bm Z_t^\top\mid\bm y_t,C_t=k,\bm X_t)$, and $\E\{\exp(Z_{tj})\mid\bm y_t,C_t=k,\bm X_t\}$. Monte Carlo and Markov chain Monte Carlo (MCMC)-based EM methods approximate these quantities through simulation \citep{WeiTanner1990,GeorgescuEtAl2014,SilvaEtAl2019}. Alternative approaches include importance-sampling gradients for dimension-reduced Poisson-lognormal models \citep{BatardiereEtAl2025IS} and composite likelihood methods based on lower-dimensional contributions \citep{StoehrRobin2026}.

The variational Gaussian approximation (VGA) provides a tractable approach through the closed-form exponential moments of Gaussian variational distributions, allowing deterministic evaluation of emission bounds \citep{ArridgeEtAl2018,ChiquetEtAl2018,ChiquetEtAl2019,SubediBrowne2020}. We approximate the state-conditional posterior $p(\bm Z_t\mid\bm y_t,C_t=k,\bm X_t)$ by $q_{tk}(\bm Z_t)=\Normal_d(\bm m_{tk},\bm S_{tk})$. To preserve temporal dependence, we retain a joint variational distribution $q_C(\bm C)$ over the state sequence, whose coordinate update has an HMM form \citep{GhahramaniJordan1997,BishopWinn2003,WainwrightJordan2008}. This gives the structured variational approximation.
\begin{equation}
q(\bm C,\bm Z)
=q_C(\bm C)
\prod_{t=1}^T\prod_{k=1}^K
q_{tk}(\bm Z_t)^{\I(C_t=k)}.
\label{eq:qfamily}
\end{equation}

The global evidence lower bound (ELBO) is
\begin{equation}
\vELBO(q,\Theta)
=\E_q\{\log p_\Theta(\bm C,\bm Z,\bm y\mid\bm X)\}
+\mathcal H(q).
\label{eq:globalelboDef}
\end{equation}
The identity
\begin{equation}
\log p_\Theta(\bm y\mid\bm X)
=\vELBO(q,\Theta)
+\KL\!\left\{q(\bm C,\bm Z)\middle\|
p_\Theta(\bm C,\bm Z\mid\bm y,\bm X)\right\}
\label{eq:klidentity}
\end{equation}
relates the global bound to the Kullback--Leibler divergence, where
\[
\KL\!\left\{q(\bm C,\bm Z)\middle\|
p_\Theta(\bm C,\bm Z\mid\bm y,\bm X)\right\}
=\E_q\!\left[
\log\frac{q(\bm C,\bm Z)}
{p_\Theta(\bm C,\bm Z\mid\bm y,\bm X)}
\right].
\]
Its non-negativity makes $\vELBO(q,\Theta)$ a lower bound on the observed-data log-likelihood. For fixed $\Theta$, maximizing $\vELBO(q,\Theta)$ over $q(\bm C,\bm Z)$ minimizes this divergence within the chosen variational family \citep{WainwrightJordan2008,OrmerodWand2012,BleiEtAl2017}.

We fit the model by alternating a variational E-step with a blockwise M-step, and let $h$ index the resulting outer cycle. Given $\Theta^{(h)}$, the variational E-step first updates the local Gaussian factors and then the joint distribution $q_C(\bm C)$ over the state sequence. Each Gaussian factor is updated through an inner iteration indexed by $i$. The M-step subsequently updates $\Theta$ with the variational distribution fixed.

Write
\begin{equation}
\tau_{tk}=q_C(C_t=k),\qquad
\xi_{t,k\ell}=q_C(C_{t-1}=k,C_t=\ell),
\label{eq:variationalposterior}
\end{equation}
and define the local bound
\begin{equation}
\localELBO_{tk}
=\E_{q_{tk}}\!\left[
\log p_\Theta(\bm y_t\mid\bm Z_t,C_t=k,\bm X_t)
+\log p_\Theta(\bm Z_t\mid C_t=k)
-\log q_{tk}(\bm Z_t)\right].
\label{eq:localdef}
\end{equation}
The corresponding variational bound satisfies $\localELBO_{tk}\leq\log b_{tk}$. Exponentiating the bound gives $\widetilde b_{tk}=\exp(\localELBO_{tk})$, which we use as the variational emission weight for state $k$ at time $t$. Closely related variational-bound responsibility updates are used in latent-trait mixtures \citep{GolliniMurphy2014,TangEtAl2015} and Poisson-lognormal mixtures \citep{SubediBrowne2020,SilvaEtAl2023,PayneEtAl2025}. Substitution into \cref{eq:globalelboDef} yields
\begin{align}
\vELBO(q,\Theta)
={}&\sum_k\tau_{1k}\log\pi_k
+\sum_{t=2}^T\sum_{k,\ell}\xi_{t,k\ell}\log a_{k\ell}
+\mathcal H(q_C)
\notag\\
&+\sum_{t=1}^T\sum_{k=1}^K\tau_{tk}\localELBO_{tk}.
\label{eq:globalelbo}
\end{align}

\subsection{Structured variational EM algorithm}\label{subsec:local_update}

\paragraph{Variational E-step}
Fix $\Theta^{(h)}$. We first update each $q_{tk}(\bm Z_t)=\Normal_d(\bm m_{tk},\bm S_{tk})$ to increase the local bound. Since
$\E_{q_{tk}}[\exp(Z_{tj})]=\exp(m_{tk,j}+\frac{1}{2}S_{tk,jj})$,
the local bound is
\begin{align}
\localELBO_{tk}
={}&\sum_{j=1}^d\left[
y_{tj}(\eta_{tjk}+m_{tk,j})
-\exp\!\left(\eta_{tjk}+m_{tk,j}+\frac{1}{2}S_{tk,jj}\right)
-\log(y_{tj}!)\right]
\notag\\
&-\frac12\Bigl[
\tr(\bm\Sigma_k^{-1}\bm S_{tk})
+(\bm m_{tk}-\bm\mu_k)^\top\bm\Sigma_k^{-1}
(\bm m_{tk}-\bm\mu_k)
\notag\\
&\qquad+\log|\bm\Sigma_k|-\log|\bm S_{tk}|-d\Bigr].
\label{eq:localelbo}
\end{align}

For a square matrix $\bm M$, $\diag(\bm M)$ denotes its diagonal as a vector, while $\operatorname{Diag}(\bm b)$ denotes the diagonal matrix formed from a vector $\bm b$. Define
\begin{equation}
\bm r_{tk}=\exp\!\left\{
\bm\eta_{tk}+\bm m_{tk}+\frac12\diag(\bm S_{tk})\right\}.
\label{eq:r}
\end{equation}
For fixed model parameters, the local bound is strictly jointly concave in $(\bm m_{tk},\bm S_{tk})$ over $\mathbb R^d$ and the set of positive-definite covariance matrices \citep{SubediBrowne2020}. Its gradient with respect to $\bm m_{tk}$ and the stationarity equation for $\bm S_{tk}$ are
\begin{align}
\nabla_{\bm m_{tk}}\localELBO_{tk}
&=\bm y_t-\bm r_{tk}
-\bm\Sigma_k^{-1}(\bm m_{tk}-\bm\mu_k),
\label{eq:mgradient}\\
\bm S_{tk}^{-1}
&=\bm\Sigma_k^{-1}+\operatorname{Diag}(\bm r_{tk}).
\label{eq:Sfixedpoint}
\end{align}

At inner iteration $i$, we evaluate $\bm r_{tk}$ at the current values
$(\bm m_{tk}^{[i]},\bm S_{tk}^{[i]})$. This gives a fixed-point update for $\bm S_{tk}$ and a Newton step for $\bm m_{tk}$:
\begin{align}
\widetilde{\bm S}_{tk}
&=\{\bm\Sigma_k^{-1}+\operatorname{Diag}(\bm r_{tk}^{[i]})\}^{-1},
\label{eq:Scandidate}\\
\widetilde{\bm m}_{tk}
&=\bm m_{tk}^{[i]}+\widetilde{\bm S}_{tk}
\left\{\bm y_t-\bm r_{tk}^{[i]}
-\bm\Sigma_k^{-1}(\bm m_{tk}^{[i]}-\bm\mu_k)\right\}.
\label{eq:mcandidate}
\end{align}
The covariance update is implicit because $\bm r_{tk}$ itself depends on the current variational covariance matrix through $\diag(\bm S_{tk})$.

A common damping factor updates both quantities:
\begin{equation}
\begin{aligned}
\bm m_{tk}^{[i+1]}
&=(1-\rho)\bm m_{tk}^{[i]}+\rho\widetilde{\bm m}_{tk},\\
\bm S_{tk}^{[i+1]}
&=(1-\rho)\bm S_{tk}^{[i]}+\rho\widetilde{\bm S}_{tk},
\qquad \rho\in\{1,2^{-1},2^{-2},\ldots\}.
\end{aligned}
\label{eq:backtracking}
\end{equation}
We halve $\rho$ until the proposed update does not decrease the local bound; if no candidate satisfies this condition, we retain the current factor. The accepted inner updates provide $(\bm m_{tk},\bm S_{tk})$ and the local log-emission bound used in the subsequent forward--backward update.

With the local Gaussian factors fixed, we update $q_C(\bm C)$. The coordinate maximizer of \cref{eq:globalelbo} is
\begin{equation}
q_C(\bm C)\propto
\pi_{C_1}\prod_{t=2}^T a_{C_{t-1},C_t}
\prod_{t=1}^T\widetilde b_{t,C_t},
\qquad
\widetilde b_{tk}=\exp(\localELBO_{tk}).
\label{eq:qC}
\end{equation}
For fixed local Gaussian factors, $q_C(\bm C)$ has the form of an HMM with variational emission weights $\widetilde b_{tk}$, or equivalently log-emission weights $\log\widetilde b_{tk}=\localELBO_{tk}$. Its marginal probabilities follow from the standard scaled forward--backward recursions. The forward recursion is
\begin{align}
u_1(k)&=\pi_k\widetilde b_{1k},\quad
c_1=\sum_k u_1(k),\quad
\widetilde\alpha_1(k)=\frac{u_1(k)}{c_1},
\notag\\
u_t(k)&=\widetilde b_{tk}
\sum_{\ell=1}^K\widetilde\alpha_{t-1}(\ell)a_{\ell k},\quad
c_t=\sum_k u_t(k),\quad
\widetilde\alpha_t(k)=\frac{u_t(k)}{c_t}.
\label{eq:forward}
\end{align}
Set $\widetilde\beta_T(k)=1$ and run the scaled backward recursion
\begin{equation}
\widetilde\beta_{t-1}(k)
=\frac{1}{c_t}\sum_{\ell=1}^K
a_{k\ell}\widetilde b_{t\ell}\widetilde\beta_t(\ell),
\qquad t=T,\ldots,2.
\label{eq:backward}
\end{equation}
The resulting variational smoothing probabilities are
\begin{align}
\tau_{tk}
&=\frac{\widetilde\alpha_t(k)\widetilde\beta_t(k)}
{\sum_s\widetilde\alpha_t(s)\widetilde\beta_t(s)},
\notag\\
\xi_{t,k\ell}
&=\frac{\widetilde\alpha_{t-1}(k)a_{k\ell}
\widetilde b_{t\ell}\widetilde\beta_t(\ell)}{c_t},
\qquad t=2,\ldots,T.
\label{eq:smoothing}
\end{align}
Here $\tau_{tk}$ approximates
$\Pr(C_t=k\mid\bm y_{1:T},\bm X_{1:T})$, while $\xi_{t,k\ell}$ approximates the corresponding pairwise probability
$\Pr(C_{t-1}=k,C_t=\ell\mid\bm y_{1:T},\bm X_{1:T})$.
At the optimal $q_C(\bm C)$, the global bound is obtained directly from the forward scaling constants:
\begin{equation}
\vELBO(\widehat q_C,\{q_{tk}\},\Theta)
=\log\sum_{\bm C}\pi_{C_1}
\prod_{t=2}^T a_{C_{t-1},C_t}
\prod_{t=1}^T\widetilde b_{t,C_t}
=\sum_{t=1}^T\log c_t.
\label{eq:optimizedelbo}
\end{equation}

The global ELBO in \cref{eq:optimizedelbo} is evaluated at the end of each variational E-step, before updating the model parameters. Convergence is monitored by comparing successive ELBO values. If the stopping criterion is satisfied, the algorithm terminates without performing an additional M-step. Otherwise, the resulting moments and smoothing probabilities are used in the M-step updates.

\paragraph{M-step}\label{subsec:mstep}
Fix the joint variational distribution $q(\bm C,\bm Z)$ obtained from the variational E-step. Because $q(\bm C,\bm Z)$ is fixed, the entropy term $\mathcal H(q)$ does not depend on $\Theta$, and the parameter-dependent part of the bound is
\begin{equation}
\widetilde Q(\Theta\mid q)
=\E_q\{\log p_\Theta(\bm y,\bm C,\bm Z\mid\bm X)\}.
\label{eq:variationalQ}
\end{equation}
We update the parameter blocks by conditional maximization of
\cref{eq:variationalQ}. The initial and transition probabilities update as
\begin{equation}
\pi_k^{(h+1)}=\tau_{1k},\qquad
a_{k\ell}^{(h+1)}
=\frac{\sum_{t=2}^T\xi_{t,k\ell}}
{\sum_{t=2}^T\sum_{s=1}^K\xi_{t,ks}}.
\label{eq:piAupdate}
\end{equation}

The latent Gaussian parameters update as
\begin{align}
\bm\mu_k^{(h+1)}
&=\frac{\sum_t\tau_{tk}\bm m_{tk}}{\sum_t\tau_{tk}},
\label{eq:muupdate}\\
\bm\Sigma_k^{(h+1)}
&=\frac{\sum_t\tau_{tk}\left[
\bm S_{tk}+(\bm m_{tk}-\bm\mu_k^{(h+1)})
(\bm m_{tk}-\bm\mu_k^{(h+1)})^\top\right]}
{\sum_t\tau_{tk}}.
\label{eq:sigmaupdate}
\end{align}

For response $j$, $\bm\beta_{kj}^{(h+1)}$ solves the weighted score equation
\begin{equation}
\sum_{t=1}^T\tau_{tk}\bm x_{tj}
\left[y_{tj}-\exp\!\left(
\bm x_{tj}^\top\bm\beta_{kj}^{(h+1)}+o_j^{(h)}+m_{tk,j}
+\frac{1}{2}S_{tk,jj}\right)\right]=\bm0,
\label{eq:betascore}
\end{equation}
which we solve by iteratively reweighted least squares (IRLS) with weights $\tau_{tk}$ \citep{Green1984}. The regression update thus takes the form of a weighted Poisson regression for each state-response pair $(k,j)$, with state membership represented by the variational smoothing probabilities and latent Gaussian variation incorporated through the offset
\[
\mathrm{offset}_{tkj}^{(h)}
=o_j^{(h)}+m_{tk,j}+\frac12S_{tk,jj}.
\]
The response-specific intercept then has the closed-form update
\begin{equation}
o_j^{(h+1)}=\log
\frac{\sum_{t,k}\tau_{tk}y_{tj}}
{\sum_{t,k}\tau_{tk}\exp\!\left(
\bm x_{tj}^\top\bm\beta_{kj}^{(h+1)}
+m_{tk,j}+\frac{1}{2}S_{tk,jj}\right)}.
\label{eq:baselineupdate}
\end{equation}
We solve the coefficient equations using $o_j^{(h)}$, then update the intercept and apply the centering operation in \cref{eq:recenter}.

Only the sum $o_j+Z_{tj}$ enters the Poisson intensity. We select a representative from this equivalence class by imposing
\begin{equation}
\sum_{k=1}^K w_k\bm\mu_k=\bm0,
\qquad
w_k=\frac1T\sum_{t=1}^T\tau_{tk}.
\label{eq:centerconstraint}
\end{equation}
With $\bm c_\mu=\sum_kw_k\bm\mu_k$, each outer iteration applies
\begin{equation}
\bm\mu_k\leftarrow\bm\mu_k-\bm c_\mu,\qquad
\bm m_{tk}\leftarrow\bm m_{tk}-\bm c_\mu,\qquad
\bm o\leftarrow\bm o+\bm c_\mu.
\label{eq:recenter}
\end{equation}
Because the transformation leaves both
$\bm o+\bm m_{tk}$ and $\bm m_{tk}-\bm\mu_k$ unchanged, this joint reparameterization of the model parameters and variational means preserves the variational objective and completes the blockwise M-step.

\paragraph{Implementation}\label{subsec:fitting}

\Cref{alg:structured_vem} summarizes the proposed structured variational EM algorithm, which alternates between local Gaussian variational updates, state-sequence inference, and blockwise parameter estimation.

\begin{algorithm}[!htbp]
\caption{Structured variational EM for hidden Markov MPLN regression}
\label{alg:structured_vem}
\small
\begin{algorithmic}[1]

\Require Observations $\bm y_{1:T}$, covariates $\bm X_{1:T}$,
number of states $K$, and maximum number of iterations $H_{\max}$.

\Ensure Parameter estimates $\widehat{\Theta}$ and
variational distribution $\widehat q$.

\State Initialize $\Theta^{(0)}$ and the local Gaussian factors.

\For{$h=1,\ldots,H_{\max}$}

    \Statex \textit{Variational E-step}

    \State Update the local Gaussian factors
    $(\bm m_{tk},\bm S_{tk})$ for all $t,k$.

    \State Compute the variational emission weights
    $\widetilde b_{tk}=\exp(\localELBO_{tk})$.

    \State Obtain $\tau_{tk}$ and $\xi_{t,k\ell}$
    via the scaled forward--backward recursions.

    \State Evaluate the global ELBO using
    \cref{eq:optimizedelbo}.

    \State Retain the current fit if its ELBO exceeds
    the best recorded value.

    \If{the convergence criterion is satisfied}
        \State \textbf{break}
    \EndIf

    \Statex \textit{Variational M-step}

    \State Update $\bm\pi,\bm A,\bm\mu_k,\bm\Sigma_k,
    \bm\beta_{kj}$, and $\bm o$.

    \State Apply the centering operation in
    \cref{eq:recenter}.

\EndFor

\State Reoptimize the variational factors and recompute
the global ELBO for both the best recorded fit
and the fit at loop termination.

\State Select the valid fit with the larger ELBO.

\State \Return $\widehat{\Theta}$ and $\widehat q$.

\end{algorithmic}
\end{algorithm}

We initialize the state means using $K$-means clustering on $\log(\bm y_t+\bm 1)$ and perturb the latent means, intercepts, and regression coefficients across random starts. The transition rows are drawn from Dirichlet distributions that favor their diagonal entries, while $\bm\pi$ is drawn from a symmetric Dirichlet distribution. We use five random starts, each with a maximum of 150 outer iterations, and retain the fit with the largest ELBO after reoptimizing the variational factors.

With unrestricted $d\times d$ local covariances, the leading cost per outer iteration is
$O(TKd^3+TK^2+TKdp^2+Kdp^3)$.
The first term comes from dense local covariance operations and the second from the forward--backward recursions. The remaining terms come from the state- and response-specific weighted regressions. The stated complexity assumes that the numbers of inner Gaussian updates and IRLS iterations remain bounded. Storing all $\bm S_{tk}$ requires $O(TKd^2)$ memory. Covariance estimation is therefore the main scaling bottleneck when $d$ is large; structured, sparse, or low-rank parameterizations can reduce this cost.

\paragraph{State summaries}\label{subsec:postfit}
Because HMM state labels are arbitrary, we relabel them after fitting \citep{Stephens2000,ZucchiniEtAl2016}. We use the smoothing probabilities to order the states and construct marginal correlation summaries. The ordering is based on marginal means weighted by the smoothing probabilities:
\begin{equation}
\bar\nu_{kj}=
\frac{\sum_{t=1}^T\tau_{tk}\nu_{tjk}}{\sum_{t=1}^T\tau_{tk}},
\qquad
\bar\nu_{k\cdot}=\frac1d\sum_{j=1}^d\bar\nu_{kj}.
\label{eq:stateorder}
\end{equation}

The maximum a posteriori (MAP) state path under the variational distribution $q_C(\bm C)$ is obtained using the Viterbi recursion with the same variational emission weights \citep{Viterbi1967,Rabiner1989}. The resulting path serves as an approximation to the MAP state path under the true posterior distribution. For reporting, we relabel this path and reorder the fitted parameters and summaries in ascending order of $\bar\nu_{k\cdot}$. For $K=3$, this gives the labels low, medium, and high. This reordering leaves the fitted model unchanged.

To characterize contemporaneous dependence on the response scale, we construct state-specific marginal correlation matrices by integrating the conditional response moments over the empirical covariate distribution within each regime. This approach incorporates both latent Gaussian dependence and variation in the covariate-dependent response means. Define
\begin{equation}
\omega_{tk}=\frac{\tau_{tk}}{\sum_{s=1}^T\tau_{sk}},\qquad
\bar{\bm\nu}_k=\sum_{t=1}^T\omega_{tk}\bm\nu_{tk},\qquad
\bm M_k=\sum_{t=1}^T\omega_{tk}\bm\nu_{tk}\bm\nu_{tk}^\top,
\label{eq:empiricalmoments}
\end{equation}
where $\bm\nu_{tk}=(\nu_{t1k},\ldots,\nu_{tdk})^\top$.

Let $\Had$ denote the Hadamard product, that is, elementwise matrix multiplication. Define
\begin{align}
\bm V_k
&=\bm M_k\Had\left[\exp(\Sigma_{k,ij})\right]_{i,j=1}^d
+\operatorname{Diag}(\bar{\bm\nu}_k)
-\bar{\bm\nu}_k\bar{\bm\nu}_k^\top,
\notag\\
\bm D_k
&=\operatorname{Diag}\{\diag(\bm V_k)\},\qquad
\bm R_k=\bm D_k^{-1/2}\bm V_k\bm D_k^{-1/2}.
\label{eq:aggregatecorrelation}
\end{align}
\Cref{eq:aggregatecorrelation} follows from the law of total covariance and the conditional moments in \cref{eq:obsmean,eq:obsvar,eq:obscov}, applied to the empirical covariate distribution weighted by the state-$k$ smoothing probabilities. The matrix $\bm R_k$ is the corresponding smoothing-weighted marginal correlation matrix.

\section{Model selection}\label{sec:model_selection}

We compare candidate numbers of states using the Akaike information criterion (AIC), Bayesian information criterion (BIC), and integrated completed likelihood (ICL). In classical likelihood-based model selection, AIC and BIC penalize model complexity by $2D_K$ and $D_K\log T$, respectively, where $D_K$ is the number of free model parameters \citep{Akaike1974,Schwarz1978}. The asymptotic properties of these criteria for regular hidden Markov models have been investigated by \citet{YonekuraEtAl2021}. ICL additionally incorporates state-allocation uncertainty, thereby favoring models with more clearly separated latent states \citep{BiernackiEtAl2000,VolantEtAl2014}.

The observed-data log-likelihood cannot generally be evaluated exactly because the state-specific MPLN emission probabilities involve intractable integrals, as discussed in Section~\ref{sec:inference}. For variational MPLN mixtures, \citet{SubediBrowne2020} use the optimized evidence lower bound (ELBO) in place of the maximized observed-data log-likelihood when computing BIC. Following this approach, we construct ELBO-based analogues of AIC, BIC, and ICL.

For a candidate model with $K$ states, let
\[
\widehat{\mathcal F}_K
=
\mathcal F(\widehat q_K,\widehat\Theta_K)
\]
denote the optimized ELBO attained by the selected fit, where $\widehat q_K$ and $\widehat\Theta_K$ are the corresponding variational distribution and parameter estimates. The three criteria are defined as
\begin{equation}
\begin{aligned}
\mathrm{AIC}_{\mathrm{ELBO}}(K)
&=-2\widehat{\mathcal F}_K+2D_K,\\
\mathrm{BIC}_{\mathrm{ELBO}}(K)
&=-2\widehat{\mathcal F}_K+D_K\log T,\\
\mathrm{ICL}_{\mathrm{ELBO}}(K)
&=\mathrm{BIC}_{\mathrm{ELBO}}(K)
+2\mathcal H(\widehat q_{C,K}).
\end{aligned}
\label{eq:elbo_criteria}
\end{equation}
Smaller values indicate a preferred model.

The criteria in \cref{eq:elbo_criteria} provide computationally tractable variational analogues of the classical likelihood-based information criteria. Their relative rankings may be influenced by differences in the variational approximation gap across candidate models.

When the regression design contains no additional intercept, the number of free model parameters after imposing the $d$ centering constraints is
\begin{equation}
\begin{aligned}
D_K
&=(K-1)+K(K-1)+(Kd-d)+d+Kdp
+\frac{Kd(d+1)}{2}\\
&=(K-1)+K(K-1)+Kd+Kdp
+\frac{Kd(d+1)}{2}.
\end{aligned}
\label{eq:elbo_parameter_count}
\end{equation}
The five parameter blocks correspond to the initial-state distribution, the transition matrix, the location parameters, the regression coefficients, and the state-specific covariance matrices. In particular, the location parameters comprise $Kd-d$ free latent Gaussian means after centering and $d$ response-specific intercepts, giving a total of $Kd$ free parameters. Each state-specific covariance matrix contributes $d(d+1)/2$ free parameters because it is symmetric.

The entropy penalty in the ICL criterion is the entropy of the joint variational distribution over the state sequence. Since $\widehat q_{C,K}(\bm C)$ retains the first-order Markov structure, its entropy can be expressed in terms of the fitted marginal and pairwise smoothing probabilities:
\begin{equation}
\begin{aligned}
\mathcal H(\widehat q_{C,K})
={}&-\sum_{k=1}^K
\widehat\tau_{1k}\log\widehat\tau_{1k}\\
&-\sum_{t=2}^T\sum_{k=1}^K\sum_{\ell=1}^K
\widehat\xi_{t,k\ell}
\log\left(
\frac{\widehat\xi_{t,k\ell}}
{\widehat\tau_{t-1,k}}
\right).
\end{aligned}
\label{eq:elbo_state_entropy}
\end{equation}
Here, $\widehat\tau_{tk}$ and $\widehat\xi_{t,k\ell}$ denote the fitted marginal and pairwise state probabilities, respectively. The entropy expression follows from the chain rule for a first-order Markov distribution. We adopt the convention $0\log 0=0$; when $\widehat\tau_{t-1,k}=0$, the corresponding pairwise probabilities are also zero and their contribution is defined as zero.

We treat each multivariate time point as one sampling unit. Thus, the BIC penalty uses $T$, rather than $Td$, because the $d$ response components jointly constitute a single multivariate observation at each time point. Throughout the remainder of the paper, AIC, BIC, and ICL refer to the ELBO-based criteria defined in \cref{eq:elbo_criteria}.

The model-selection experiment considers both strong and weak state separation, since overlap among state-specific distributions can affect the selection of the number of states in hidden Markov models \citep{VolantEtAl2014,PohleEtAl2017}.

\section{Simulation study}\label{sec:simulation}

\subsection{Simulation design}\label{subsec:sim_design}

\paragraph{Simulation aims}

The simulation study systematically evaluates the estimation, state-inference, and model-selection performance of the proposed hidden Markov MPLN regression framework. The core experiments examine the recovery of regression coefficients, state-transition probabilities, marginal response means, and latent dependence parameters under different series lengths and degrees of state separation. Comparative experiments investigate the contribution of alternative emission structures to state recovery, while controlled dependence-separation experiments examine the discriminatory information provided by state-specific contemporaneous dependence. Model-selection experiments assess the ability of the ELBO-based information criteria to recover the generating number of states. The simulation design follows the ADEMP framework of aims, data-generating mechanisms, estimands, methods, and performance measures \citep{MorrisEtAl2019}.

\paragraph{Data-generating mechanisms}

Data are generated from the proposed hidden Markov MPLN regression model, with dimensions matching those of the application: $K_0=3$, $d=3$, and $p=7$. The covariates comprise five Gaussian AR(1) processes and a 24-hour sine--cosine pair. The generating transition matrix is
\[
\bm A_0=
\begin{pmatrix}
0.92&0.07&0.01\\
0.05&0.90&0.05\\
0.01&0.08&0.91
\end{pmatrix}.
\]

The initial state is drawn from the stationary distribution of $\bm A_0$. The strong and weak mean-separation scenarios differ only in the distances between latent state means: relative to the common center, the contrasts under weak separation are 60\% of those under strong separation. Under the baseline covariance design, the average off-diagonal latent correlation ranges from 0.50 to 0.59 across states.

The core recovery experiment considers $T\in\{2160,4320\}$ under both mean-separation levels. The comparative experiment fixes $T=4320$ and considers strongly positive, weakly positive, and negative latent correlations at each separation level. The same generated data sets are used across competing models to facilitate paired performance comparisons.

To isolate the contribution of contemporaneous dependence, an additional experiment imposes identical latent means, regression coefficients, and marginal latent variances across states, while allowing the off-diagonal covariance elements to vary. Specifically, $\bm\Sigma_k=0.09\bm R(\rho_k)$, where $\bm R(\rho_k)$ is an equicorrelation matrix. Four dependence-separation scenarios are considered, as summarized in \cref{tab:dependence_design}, with $T=4320$ in each scenario. Consequently, conditional univariate marginal distributions are identical across states, and any differences in the joint emission distributions arise exclusively from contemporaneous dependence.

\begin{table}[!htbp]
\centering
\small
\caption{Latent correlation settings for the dependence-only experiment.}
\label{tab:dependence_design}
\begin{tabular}{lccc}
\toprule
Dependence separation & $\rho_1$ & $\rho_2$ & $\rho_3$\\
\midrule
Strong   & -0.40 & 0.30 & 0.85\\
Moderate & -0.20 & 0.30 & 0.70\\
Weak     &  0.10 & 0.30 & 0.50\\
None     &  0.30 & 0.30 & 0.30\\
\bottomrule
\end{tabular}
\end{table}

The model-selection experiment compares candidate models with $K\in\{2,3,4,5\}$ under both mean-separation levels. Each design cell contains 50 independent replicates.

\paragraph{Estimation and performance measures}

All fitted models use five random starts, retaining the fit with the largest attained model-specific objective. Estimated state labels are aligned by ordering their marginal response means in \cref{eq:stateorder} for the mean-separation experiments. In the dependence-only experiment, where mean-based ordering is inappropriate, labels are aligned using the permutation that maximizes path accuracy.

State-path recovery is evaluated using Viterbi path accuracy, state-specific precision, recall, and F1 scores, where F1 is the harmonic mean of precision and recall. Macro-F1 is calculated as the arithmetic mean of the state-specific F1 scores, assigning equal weight to each state. The adjusted Rand index (ARI) is additionally reported in the dependence-only experiment as a label-invariant measure of state recovery.

Entrywise root mean squared errors (RMSEs) assess the recovery of $\bm A$, $\bm\beta$, $\bm\Sigma_k$, the off-diagonal latent correlations, and the marginal state means. The latter are averaged over each generated covariate path. Model-selection performance is evaluated using the selection proportions of AIC, BIC, and ICL. Monte Carlo standard errors (MCSEs) are calculated as
\[
\operatorname{MCSE}(\bar{\psi})=\frac{s_\psi}{\sqrt{R}},
\]
where $\bar\psi$ is the mean of the replicate-specific performance measures, $s_\psi$ is their sample standard deviation, and $R=50$. For paired model comparisons, MCSEs and 95\% confidence intervals are calculated from replicate-specific performance differences.

\subsection{Parameter recovery}\label{subsec:sim_recovery}

The proposed method achieves accurate recovery of regression coefficients, state-transition probabilities, marginal response means, and latent dependence parameters under both mean-separation settings (\cref{tab:simcore}). Increasing $T$ from 2160 to 4320 reduces all reported parameter RMSEs. In particular, the RMSE of the regression coefficients decreases from 0.02016 to 0.01475 under strong mean separation and from 0.02086 to 0.01506 under weak mean separation. Similar improvements are observed for the transition probabilities, latent covariance matrices, and latent correlations. Mean state-decoding accuracy remains approximately 96\% under strong separation and 90\% under weak separation, indicating that longer series primarily enhance parameter estimation, whereas emission separation plays a more pronounced role in state recovery.

\begin{table}[!htbp]
\centering
\small
\caption{Core recovery experiment. Entries are means over 50 replicates, with Monte Carlo standard errors in parentheses.}
\label{tab:simcore}
\resizebox{\textwidth}{!}{%
\begin{tabular}{clcccccc}
\toprule
$T$ & Separation & Path accuracy & Transition RMSE & State-mean RMSE & $\bm\beta$ RMSE & Covariance RMSE & Correlation RMSE\\
\midrule
2160 & Strong & 0.9572 (0.0011) & 0.00954 (0.00052) & 1.194 (0.078) & 0.02016 (0.00045) & 0.00573 (0.00023) & 0.03996 (0.00119)\\
2160 & Weak & 0.8944 (0.0018) & 0.01204 (0.00085) & 1.071 (0.061) & 0.02086 (0.00048) & 0.00607 (0.00023) & 0.03968 (0.00166)\\
4320 & Strong & 0.9590 (0.0006) & 0.00672 (0.00037) & 0.843 (0.046) & 0.01475 (0.00029) & 0.00418 (0.00014) & 0.02743 (0.00100)\\
4320 & Weak & 0.8977 (0.0013) & 0.00890 (0.00057) & 0.739 (0.035) & 0.01506 (0.00033) & 0.00452 (0.00016) & 0.02710 (0.00104)\\
\bottomrule
\end{tabular}%
}
\begin{minipage}{0.97\textwidth}
\footnotesize\textit{Note:} Path accuracy refers to the Viterbi path obtained from the variational emission weights $\widetilde b_{tk}$. State-mean RMSE is measured on the response scale. Relative to the smallest adjacent state-mean contrast, the four RMSE values are 3.92\%, 5.68\%, 2.77\%, and 3.93\%. Covariance RMSE is measured on the latent log-intensity scale, and correlation RMSE is computed using off-diagonal entries only.
\end{minipage}
\end{table}

For $T=4320$ under strong mean separation, the replicate-averaged estimates of self-transition probabilities, marginal response levels, latent correlations, and latent covariances were close to their generating values in all three states (\cref{tab:simtruth}).

\begin{table}[!htbp]
\centering
\small
\caption{Generating values and replicate-averaged estimates for the design with $T=4320$ and strong separation.}
\label{tab:simtruth}
\resizebox{\textwidth}{!}{%
\begin{tabular}{lrrrrrr}
\toprule
& \multicolumn{2}{c}{State 1} & \multicolumn{2}{c}{State 2} & \multicolumn{2}{c}{State 3}\\
\cmidrule(lr){2-3}\cmidrule(lr){4-5}\cmidrule(lr){6-7}
Quantity & Truth & Estimate & Truth & Estimate & Truth & Estimate\\
\midrule
Self-transition probability & 0.9200 & 0.9208 & 0.9000 & 0.8994 & 0.9100 & 0.9094\\
Mean response level & 31.398 & 31.432 & 61.929 & 61.838 & 108.003 & 107.649\\
Mean off-diagonal latent correlation & 0.5000 & 0.5049 & 0.5500 & 0.5536 & 0.5900 & 0.5919\\
Mean off-diagonal latent covariance & 0.0401 & 0.0406 & 0.0507 & 0.0507 & 0.0630 & 0.0633\\
\bottomrule
\end{tabular}%
}
\end{table}

\begin{figure}[!htbp]
\centering
\includegraphics[width=0.90\textwidth]{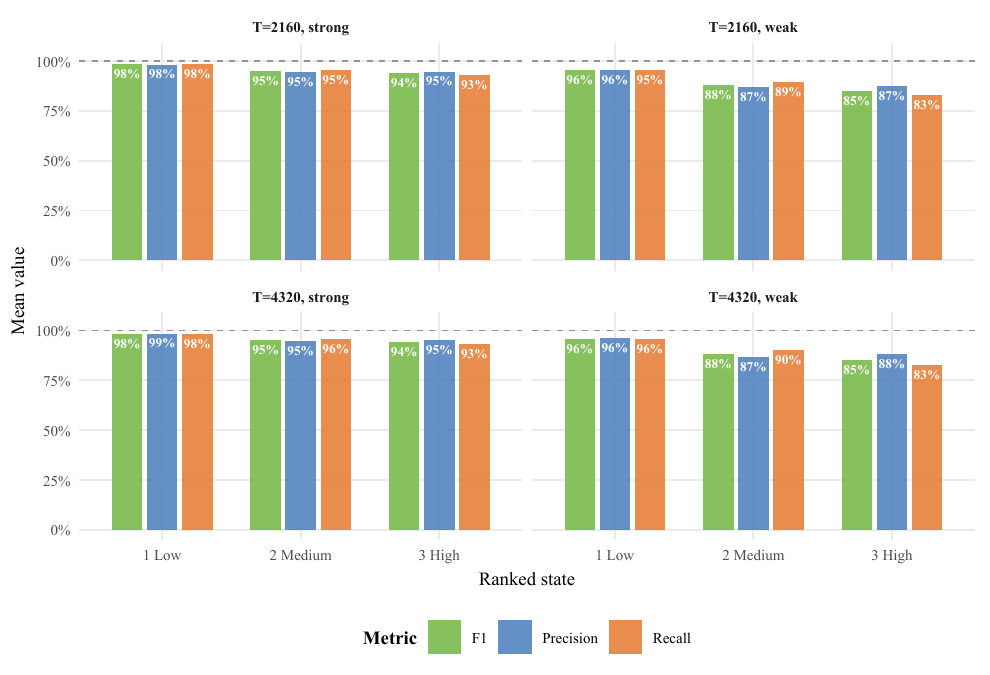}
\caption{State-specific precision, recall, and F1 scores in the core recovery experiment. Bar heights represent means over 50 replicates after matching the estimated and generating state labels.}
\label{fig:simclassification}
\end{figure}

Under weak mean separation, misclassification occurred predominantly between adjacent states (\cref{fig:simclassification}). High-state recall was 0.830 for $T=2160$ and 0.826 for $T=4320$, indicating that approximately 17\% of high-state observations were not correctly identified. In contrast, direct misclassification between the low and high states averaged at most 0.13\% under either series length. These results indicate that the main difficulty in state decoding lies in distinguishing neighboring regimes rather than separating the two extreme states.

\FloatBarrier

\paragraph{Correlation structures}\label{subsec:sim_stress_k}

Covariance recovery remained satisfactory across the three latent-correlation designs. The absolute covariance RMSE ranged from 0.0035 to 0.0043, while the correlation RMSE ranged from 0.018 to 0.035. Because the generating marginal variances were similar across designs, the absolute covariance errors can be compared directly.

\begin{figure}[!htbp]
\centering
\includegraphics[width=0.90\textwidth]{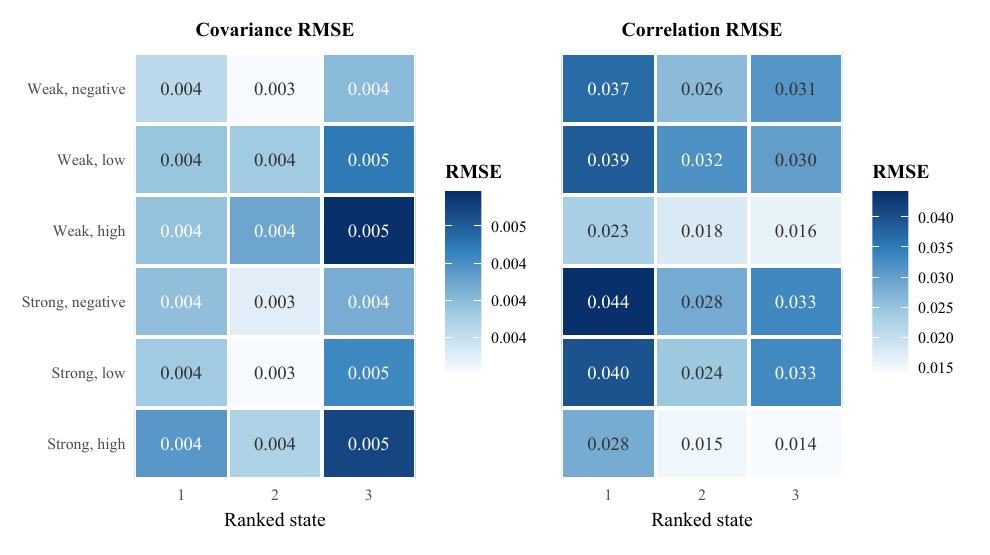}
\caption{State-specific RMSEs in the latent-correlation experiment. The left panel reports latent covariance RMSE, and the right panel reports off-diagonal latent correlation RMSE. Rows correspond to the separation levels and generating correlation structures, while columns represent the states ordered by their marginal response means.}
\label{fig:simcorrelation}
\end{figure}

Path accuracy was highest under negative latent correlations, reaching 0.995 under strong mean separation and 0.965 under weak mean separation. Under strongly positive latent correlations, the corresponding accuracies were 0.953 and 0.893, respectively. The RMSE values were broadly comparable across the three states, demonstrating satisfactory recovery of latent dependence parameters across the considered correlation structures (\cref{fig:simcorrelation}).

\FloatBarrier

\subsection{Comparative state-decoding performance}\label{subsec:sim_comparison}

\paragraph{Competing models}

To investigate the contribution of the emission structure to state recovery, we compare the proposed HMM-MPLN model with four hidden Markov regression models. All models retain a shared latent Markov chain and state-specific regression structures, while differing in their emission distributions and conditional moment specifications.

The negative binomial model (NB) assumes conditionally independent negative binomial responses with log-linear means and state- and response-specific dispersion parameters. Three multivariate Gaussian models are considered: G1 employs linear conditional means and state-specific constant covariance matrices; G2 replaces the linear means with exponential means while retaining constant covariance matrices; and G3 incorporates exponential means and covariate-dependent covariance matrices following the conditional moment structure of MPLN.

Specifically, let $\bm\nu_{tk}$ denote the conditional mean vector in G3 and $\bm D_{tk}=\operatorname{Diag}(\bm\nu_{tk})$. Its conditional covariance matrix is specified as
\begin{equation}
\bm\Omega_{tk}=\bm D_{tk}+\bm D_{tk}\left[\exp(H_{k,ij})-1\right]_{i,j=1}^d\bm D_{tk},
\label{eq:g3_covariance}
\end{equation}
where $\bm H_k$ is a state-specific positive-definite matrix. Thus, G3 shares the functional forms of the first two conditional moments of MPLN while retaining Gaussian emissions. The sequential comparison among G1, G2, G3, and MPLN provides insight into the roles of mean specification, covariate-dependent covariance, and emission distribution in state recovery.

\paragraph{Comparative results}

\begin{figure}[!htbp]
\centering
\includegraphics[width=0.98\textwidth]{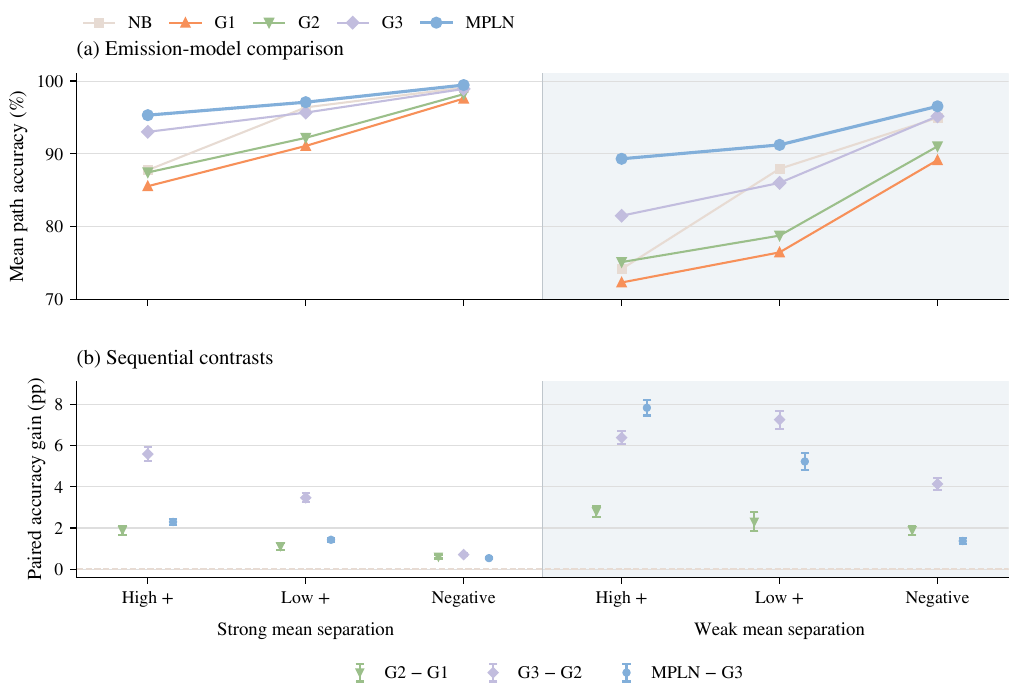}
\caption{Comparative state-decoding performance across six simulation scenarios. (a) Mean path accuracy for the five emission models. (b) Mean paired accuracy gains between successive model specifications, with error bars representing 95\% Monte Carlo confidence intervals based on 50 paired replicates. Shaded regions indicate weak mean separation.}
\label{fig:emission_comparison}
\end{figure}

\Cref{fig:emission_comparison} compares state-decoding performance across the six simulation scenarios and illustrates the successive accuracy gains associated with more flexible emission specifications.

Under weak mean separation and strongly positive latent correlations, MPLN achieves an accuracy of 89.32\%, exceeding NB, G1, G2, and G3 by 15.15, 17.01, 14.20, and 7.83 percentage points, respectively. Macro-F1 exhibits a consistent pattern, reaching 0.892 for MPLN compared with 0.739, 0.705, 0.735, and 0.806 for the competing models. These improvements indicate that the advantage is not restricted to overall classification accuracy.

\paragraph{Contribution of emission components}

The sequential Gaussian comparisons illustrate the contribution of the conditional moment structure derived in \cref{subsec:moments}. Replacing the linear mean in G1 with an exponential mean in G2 improves decoding accuracy across all six scenarios. Incorporating covariate-dependent variances and covariances in G3 yields further improvements. Under weak mean separation and strongly positive latent correlations, these successive gains amount to 2.80 and 6.38 percentage points, respectively.

MPLN further improves upon G3, with paired accuracy gains ranging from 0.54 to 7.83 percentage points across the six scenarios and all corresponding 95\% Monte Carlo confidence intervals excluding zero. The largest improvement is observed under weak mean separation and strongly positive latent correlations (95\% CI: 7.45--8.20 percentage points). These findings highlight the value of flexible conditional moment specifications and the additional discriminatory information potentially provided by the full multivariate emission distribution.

All competing models are fitted using likelihood-based EM procedures with model-specific parameter updates. Details of the estimation algorithms, initialisation strategies, and convergence criteria are provided in \ref{app:competing_models}.

\subsection{Dependence-driven regime separation}\label{subsec:sim_dependence}

\paragraph{Covariance restrictions}

To isolate the contribution of regime-specific contemporaneous dependence, we compare three HMM-MPLN specifications under the dependence-only data-generating mechanisms described in \cref{subsec:sim_design}: the unrestricted model (Full), a model with state-specific diagonal latent covariance matrices (Diagonal), and a model with a common unrestricted latent covariance matrix across states (Shared). All three specifications retain the same Markov structure and allow latent means and regression coefficients to vary across states during estimation. Consequently, Diagonal removes conditional contemporaneous dependence, whereas Shared removes state-specific heterogeneity in the latent covariance structure.

Because the conditional univariate marginal distributions are identical across the generating states, the conditional means satisfy $\nu_{tjk}=\nu_{tj}$ for all $k$. From \cref{eq:obscov}, the difference in conditional cross-component covariance between states $k$ and $\ell$ is
\begin{equation}
\Delta_{t,ij}^{(k,\ell)}=\nu_{ti}\nu_{tj}\left\{\exp(\Sigma_{k,ij})-\exp(\Sigma_{\ell,ij})\right\},\qquad i\ne j.
\label{eq:dependence_contrast}
\end{equation}
Since the conditional means are positive and the exponential function is strictly increasing, differences in the off-diagonal latent covariance elements imply distinct joint emission distributions, even when all conditional univariate marginal distributions coincide. This property provides the statistical basis for dependence-driven state separation.

\paragraph{Dependence-driven state recovery}

\begin{figure}[!htbp]
\centering
\includegraphics[width=0.98\textwidth]{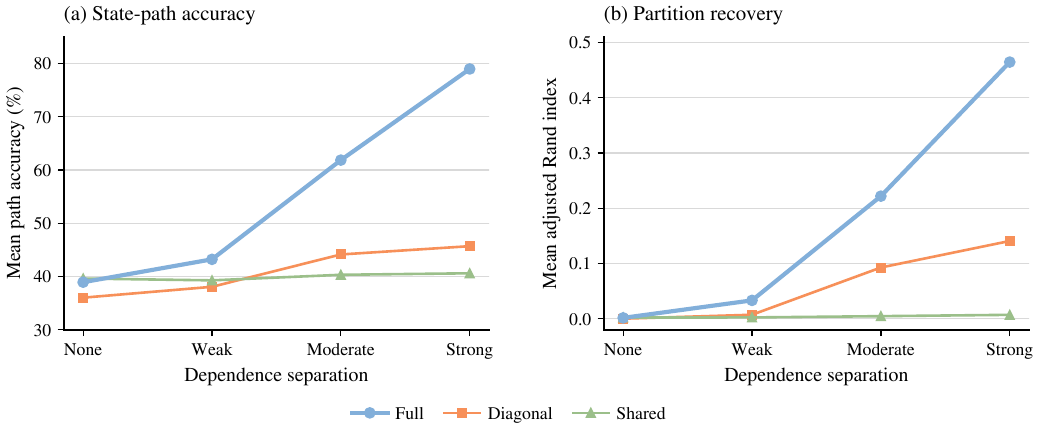}
\caption{State recovery under different degrees of dependence separation with identical conditional univariate marginal distributions across states. (a) Mean Viterbi path accuracy. (b) Mean adjusted Rand index (ARI). Each point represents the average over 50 replicates.}
\label{fig:dependence_comparison}
\end{figure}

\Cref{fig:dependence_comparison} illustrates how state recovery varies with the degree of dependence separation, as measured by mean path accuracy and ARI.

Under strong dependence separation, Full achieves a mean accuracy of 78.98\%, exceeding Diagonal and Shared by 33.27 and 38.36 percentage points, respectively. Under moderate separation, the corresponding improvements remain substantial at 17.72 and 21.53 percentage points. The ARI results exhibit a consistent pattern, indicating that these improvements reflect recovery of the underlying state partition rather than merely favorable label alignment.

The contrasting performance of Full and the restricted models demonstrates the importance of allowing contemporaneous dependence structures to vary across latent regimes. When marginal separation is absent, an unrestricted state-specific covariance structure enables the model to exploit joint response information that cannot be represented by the corresponding conditional marginal distributions alone.

In the absence of dependence separation, the ARI values of all three models remain close to zero, whereas the unrestricted model exhibits progressively improved state recovery as the differences in contemporaneous dependence increase.

\paragraph{Monte Carlo stability}

The paired performance comparisons provide evidence for the reproducibility of the observed advantages. Under strong dependence separation, the mean accuracy improvements of Full over Diagonal and Shared are 33.27 (95\% CI: 32.65--33.89) and 38.36 (95\% CI: 37.38--39.33) percentage points, respectively. Under moderate separation, the corresponding improvements are 17.72 (95\% CI: 16.46--18.97) and 21.53 (95\% CI: 20.08--22.98) percentage points. All 1,200 competing-model fits in the emission comparison satisfy their respective convergence criteria, and 596 of the 600 fits in the dependence-only experiment satisfy the convergence criterion. Restricting the paired comparisons to jointly converged fits yields essentially unchanged conclusions.

Overall, these results establish that regime-specific contemporaneous dependence can provide substantial additional discriminatory information for latent state recovery, particularly when differences in marginal response distributions are unavailable.

\subsection{Number of states}\label{subsec:sim_order}

For the model-selection experiment, models with $K=2,3,4,5$ states are fitted to the same 50 data sets generated under the three-state model at each mean-separation level. \Cref{tab:simorder} reports the selection proportions of the ELBO-based information criteria.

\begin{table}[!htbp]
\centering
\small
\caption{Model-selection results for data generated from a three-state model ($K_0=3$).}
\label{tab:simorder}
\begin{tabular}{llrrrr}
\toprule
Separation & Criterion & $K=2$ & $K=3$ & $K=4$ & $K=5$\\
\midrule
Strong & AIC & 0.00 & 1.00 & 0.00 & 0.00\\
       & BIC & 0.00 & 1.00 & 0.00 & 0.00\\
       & ICL & 0.00 & 1.00 & 0.00 & 0.00\\[2pt]
Weak & AIC & 0.00 & 0.88 & 0.10 & 0.02\\
     & BIC & 0.00 & 1.00 & 0.00 & 0.00\\
     & ICL & 1.00 & 0.00 & 0.00 & 0.00\\
\bottomrule
\end{tabular}
\end{table}

Under strong mean separation, all three criteria recover the generating number of states in every replicate. Under weak separation, BIC continues to select $K=3$ in all replicates, whereas AIC occasionally overestimates the number of states and ICL consistently selects a coarser two-state partition. Across the two separation settings, the mean minimum estimated state occupancy for the four- and five-state fits ranges from 0.017 to 0.040, indicating that overfitted solutions may contain states with relatively low occupancy.

Overall, the ELBO-based BIC consistently recovers the generating number of states under both mean-separation settings, whereas AIC and ICL exhibit different tendencies toward model complexity and state separation. For candidate fits reaching the prescribed iteration limit, the information criteria are evaluated using the attained ELBO values.

\section{Multi-city ozone application}\label{sec:empirical}

\subsection{Data and preprocessing}\label{subsec:data_protocol}

We apply the proposed model to ozone observations from Nanjing, Wuhu, and Ma'anshan, three cities in the Yangtze River Delta. Regional ozone variability is influenced by meteorological conditions as well as local and non-local emissions \citep{HuEtAl2025}. The empirical analysis focuses on regional ozone regime identification, temporal persistence, state-specific pollutant associations, and cross-city dependence.

\paragraph{City selection}
The cities were selected from 46 candidates using a similarity-based procedure. Each pairwise similarity score assigns a weight of 0.20 to each of four components---agreement in concentration level, 24-hour smoothed trend, first differences, and direction of change---and a weight of 0.10 to each of two components---shape and scale similarity. For each triplet, the overall score combines the mean and minimum of its three pairwise scores, with weights of 0.75 and 0.25, respectively. Nanjing, Wuhu, and Ma'anshan achieved the highest triplet score. This selection provides a suitable setting for investigating coordinated regional ozone dynamics among strongly associated cities.

\paragraph{Data sources and variables}
We obtained hourly updated 8-hour rolling mean O$_3$ concentrations for 2023 from the China National Environmental Monitoring Centre (\url{https://www.cnemc.cn/}). The concentrations are reported to integer precision in $\mu\mathrm{g}/\mathrm{m}^3$. Although ozone concentrations are not literal counts, the nonnegative integer-valued observations are modeled using the MPLN distribution as a working distribution. The pollutant covariates comprise hourly updated 24-hour mean concentrations of NO$_2$, PM$_{2.5}$, PM$_{10}$, SO$_2$, and CO. A 24-hour sine--cosine pair represents diurnal variation. \Cref{tab:emp_variables} summarizes the response and covariate variables and their original units.

\begin{table}[!htbp]
\centering
\small
\setlength{\tabcolsep}{5pt}
\caption{Description of the response and covariate variables used in the empirical analysis.}
\label{tab:emp_variables}

\begin{tabular}{@{}llll@{}}
\toprule
Variable & Description & Temporal scale & Original unit\\
\midrule
O$_3$ & Ozone (response) & 8-h rolling mean & $\mu\mathrm{g}/\mathrm{m}^3$\\
NO$_2$ & Nitrogen dioxide & 24-h mean & $\mu\mathrm{g}/\mathrm{m}^3$\\
PM$_{2.5}$ & Fine particulate matter & 24-h mean & $\mu\mathrm{g}/\mathrm{m}^3$\\
PM$_{10}$ & Particulate matter & 24-h mean & $\mu\mathrm{g}/\mathrm{m}^3$\\
SO$_2$ & Sulfur dioxide & 24-h mean & $\mu\mathrm{g}/\mathrm{m}^3$\\
CO & Carbon monoxide & 24-h mean & $\mathrm{mg}/\mathrm{m}^3$\\
Sine & Diurnal harmonic & 24-h cycle & Dimensionless\\
Cosine & Diurnal harmonic & 24-h cycle & Dimensionless\\
\bottomrule
\end{tabular}

\medskip
\begin{minipage}{0.96\textwidth}
\footnotesize\textit{Note:} All pollutant series are updated hourly. The five pollutant covariates are standardized separately within each city; the harmonic terms retain their original scale.
\end{minipage}

\end{table}

\paragraph{Data preprocessing}
A small number of missing observations were imputed by predictive mean matching within the multivariate imputation by chained equations framework \citep{vanBuurenGroothuisOudshoorn2011}. Alignment of the three city series by date and hour yielded $T=8760$ multivariate time points. The five pollutant covariates were standardized separately within each city to facilitate interpretation of the regression coefficients, whereas the harmonic terms retained their original scale.

\begin{figure}[H]
\centering
\includegraphics[width=0.96\textwidth]{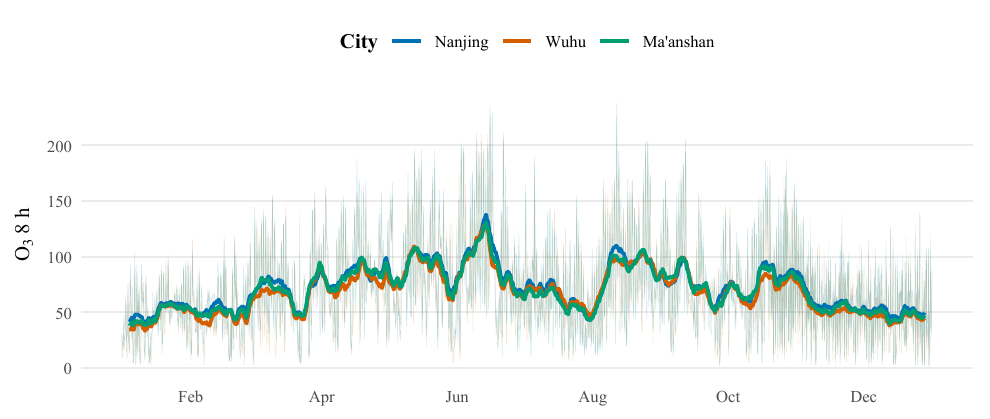}
\caption{Hourly updated 8-hour rolling mean O$_3$ concentrations in Nanjing, Wuhu, and Ma'anshan during 2023 ($\mu\mathrm{g}/\mathrm{m}^3$). Thin lines denote observed concentrations, and thick lines denote 7-day moving averages.}
\label{fig:emptimeseries}
\end{figure}

\Cref{fig:emptimeseries} displays the observed ozone series for the three cities. The series show broadly synchronized annual variation, alongside shorter-term city-specific deviations.

\subsection{Model specification and fitting}\label{subsec:emp_fitting}

We prespecified $K=3$ to obtain an interpretable three-level representation of regional ozone dynamics. The empirical model comprises $d=3$ response components and $p=7$ covariates. While the ELBO-based information criteria favor more complex specifications within the candidate range through $K=5$, the three-state model provides a parsimonious and interpretable characterization of low, medium, and high ozone regimes.

The inclusion of a 24-hour sine--cosine pair in the regression component substantially improves the model fit, reducing the ELBO-based BIC and ICL by 3109.40 and 3550.22, respectively, relative to the specification without harmonic covariates. These improvements support the incorporation of diurnal variation into the state-specific regression structure.

The fitted model exhibits stable performance across the five random initializations, with convergence attained after 101--131 outer iterations and a difference of only 2.46 between the largest and smallest final ELBO values. After state relabeling, the Viterbi-decoded paths agree with that of the retained fit at 99.0\%--100\% of time points, demonstrating the stability of the identified regional ozone regimes across the initializations considered.

\begin{figure}[!htbp]
\centering
\includegraphics[width=0.98\textwidth]{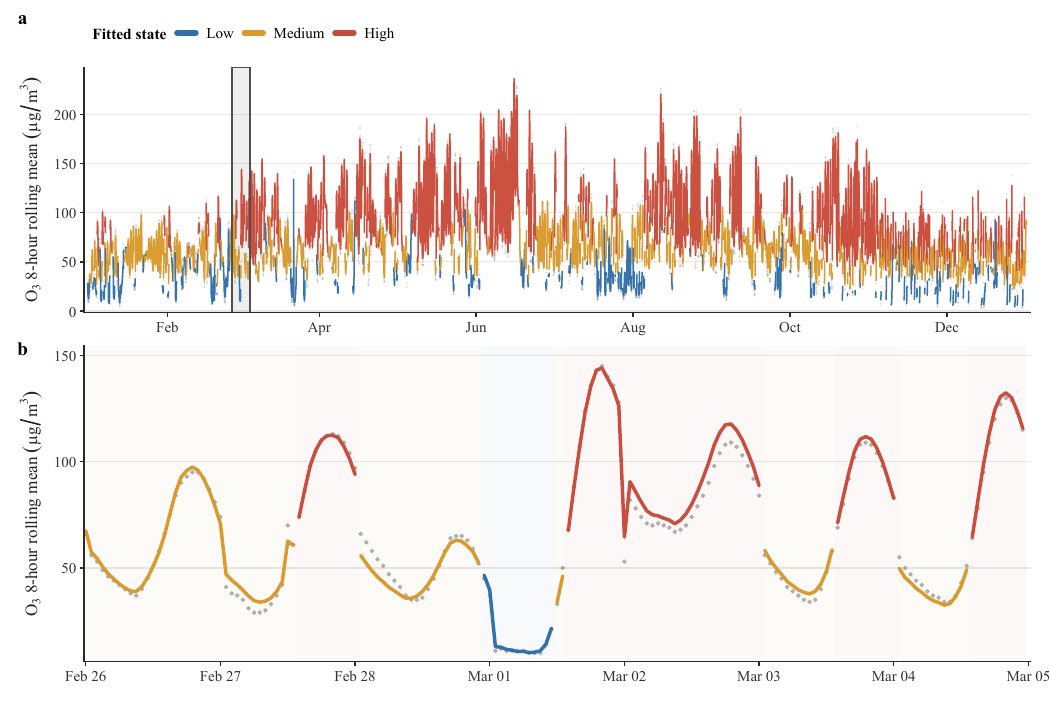}
\caption{Observed and model-fitted 8-hour rolling mean O$_3$ trajectories for Nanjing. (a) Hourly updated observations during 2023 (gray points) and fitted values (colored curves); the outlined interval is enlarged in panel (b). (b) Observed and fitted trajectories from 26 February to 4 March. Curve and background colors indicate Viterbi-decoded states. Breaks between colored fitted segments indicate decoded state transitions rather than missing observations.}
\label{fig:nanjinghourlyfit}
\end{figure}

\Cref{fig:nanjinghourlyfit} compares the observed and model-fitted O$_3$ trajectories for Nanjing and indicates the Viterbi-decoded states. The enlarged interval illustrates how the fitted values follow the main within-day fluctuations in the recorded series.

\subsection{Regime identification and transitions}\label{subsec:state_dynamics}

Based on the smoothing-weighted marginal response means, the fitted states are classified into low, medium, and high ozone regimes, representing relative concentration levels within the selected regional series. As shown in \cref{tab:empstates}, the corresponding marginal response means are 30.4, 58.0, and 100.6 $\mu\mathrm{g}/\mathrm{m}^3$, respectively. The three regimes also exhibit distinct temporal persistence, with model-implied mean durations of 10.87, 13.00, and 18.32 hours, respectively.

\begin{table}[H]
\centering
\small
\caption{State-specific smoothing-weighted marginal O$_3$ response means ($\mu\mathrm{g}/\mathrm{m}^3$) and persistence under the fitted hidden Markov chain.}
\label{tab:empstates}
\begin{tabular}{lccc}
\toprule
\multicolumn{1}{c}{State} & \shortstack{Smoothing-weighted\\marginal response mean} & $a_{kk}$ & \shortstack{Model-implied\\mean duration}\\
\midrule
Low    & 30.403  & 0.9080 & 10.87 h\\
Medium & 58.004  & 0.9231 & 13.00 h\\
High   & 100.638 & 0.9454 & 18.32 h\\
\bottomrule
\end{tabular}
\begin{minipage}{0.94\textwidth}
\footnotesize\textit{Note:} The smoothing-weighted marginal response mean is $\bar\nu_{k\cdot}$ in \cref{eq:stateorder}. Under a homogeneous first-order HMM, the mean duration of state $k$ is $1/(1-a_{kk})$ time steps, as implied by its geometric dwell-time distribution \citep{ZucchiniEtAl2016}. These model-implied durations characterize regime persistence in the hourly updated 8-hour rolling-mean ozone series.
\end{minipage}
\end{table}

With rows and columns ordered as low, medium, and high, the estimated transition matrix is
\begin{equation}
\widehat{\bm A}=
\begin{pmatrix}
0.9080&0.0853&0.0067\\
0.0261&0.9231&0.0508\\
0.0164&0.0383&0.9454
\end{pmatrix}.
\label{eq:empA}
\end{equation}
All estimated self-transition probabilities exceed 0.90, indicating substantial temporal persistence within each regime. The high regime exhibits the greatest persistence, with a self-transition probability of 0.9454. Conditional on leaving either extreme regime, transitions to the medium regime are more likely than direct transitions to the opposite extreme. The estimated transition matrix thus reveals a predominantly gradual transition pattern between regional ozone levels.

\begin{figure}[!htbp]
\centering
\begin{subfigure}[t]{0.49\textwidth}
\includegraphics[width=\linewidth]{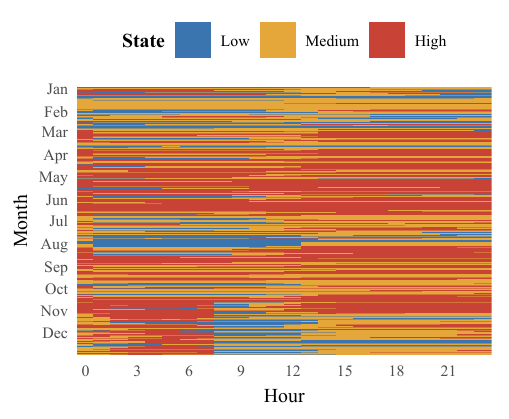}
\caption{Hourly Viterbi-decoded state.}
\end{subfigure}\hfill
\begin{subfigure}[t]{0.49\textwidth}
\includegraphics[width=\linewidth]{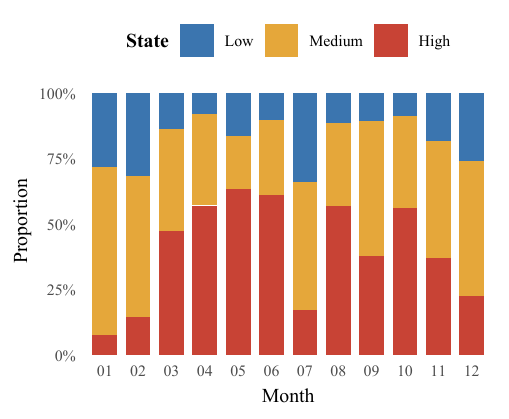}
\caption{Monthly state occupancy.}
\end{subfigure}
\caption{Temporal distribution of the three fitted states for Nanjing, Wuhu, and Ma'anshan in 2023: (a) hourly Viterbi-decoded state and (b) monthly state occupancy.}
\label{fig:empstatecalendar}
\end{figure}

The complete Viterbi-decoded path and monthly state occupancies are displayed in \cref{fig:empstatecalendar}. For the selected cities in 2023, the high state was most prevalent in May and June, whereas the low state was most prevalent during winter and July.

\subsection{State-specific covariate associations}\label{subsec:covariate_results}

\begin{figure}[!htbp]
\centering
\includegraphics[width=0.96\textwidth]{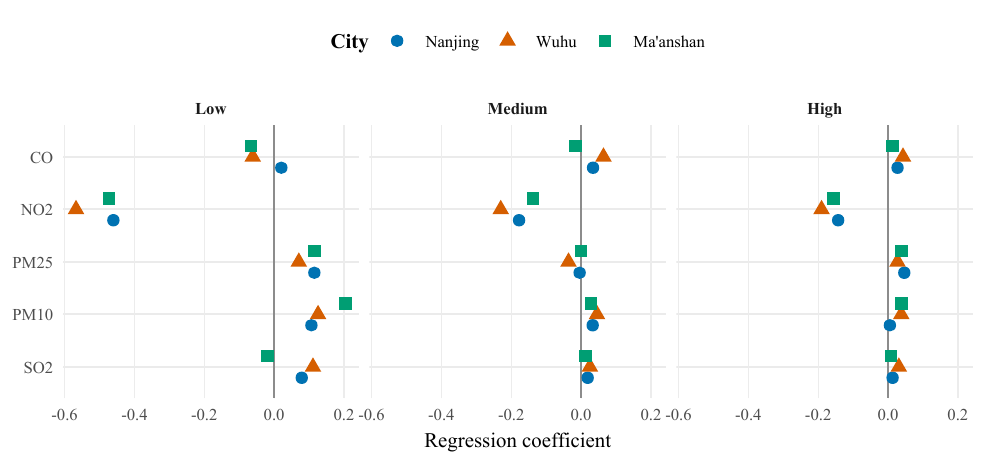}
\caption{Estimated state- and city-specific regression coefficients for the five standardized pollutant covariates.}
\label{fig:empbeta}
\end{figure}

The state-specific regression formulation provides insight into the heterogeneous relationships between ozone concentrations and co-monitored pollutants across cities and latent regimes. Among the five pollutant covariates, NO$_2$ exhibits the clearest regime-dependent pattern (\cref{fig:empbeta}). Its estimated coefficients are consistently negative across cities and states, with city-averaged values of $-0.500$, $-0.182$, and $-0.163$ in the low, medium, and high regimes, respectively. For Nanjing in the low regime, the estimated coefficient of approximately $-0.46$ corresponds to a 36.9\% lower conditional mean ozone concentration associated with a one-standard-deviation increase in the 24-hour mean NO$_2$ concentration, holding the remaining covariates and the state fixed. The pronounced differences in coefficient magnitude across regimes reveal heterogeneity in the estimated ozone--NO$_2$ relationship.

The associations with particulate matter exhibit further regime-specific patterns. The PM$_{10}$ coefficients are predominantly positive, whereas the city-averaged PM$_{2.5}$ coefficient is positive in the low and high regimes but close to zero in the medium regime. The CO and SO$_2$ coefficients exhibit greater variation across cities, illustrating the importance of response-specific regression coefficients within a shared regional state structure. The maximum variance inflation factor is 4.73, and the overall correlation between PM$_{2.5}$ and PM$_{10}$ is 0.761, suggesting that their estimated coefficients should be interpreted jointly.

Taken together, these results illustrate how state- and response-specific regression coefficients extend regional ozone analysis beyond concentration-based regime identification to the characterization of heterogeneous pollutant associations. The regression coefficients quantify conditional statistical relationships between ozone and co-monitored pollutants.

\subsection{Cross-city dependence}\label{subsec:cross_city}

The proposed framework complements state-specific regression analysis by characterizing cross-city dependence on the response scale. The smoothing-weighted marginal correlation matrices defined in \cref{eq:aggregatecorrelation} incorporate both the state-specific latent Gaussian covariance structure and variation in the covariate-dependent response means within each regime.

\begin{figure}[!htbp]
\centering
\includegraphics[width=0.90\textwidth]{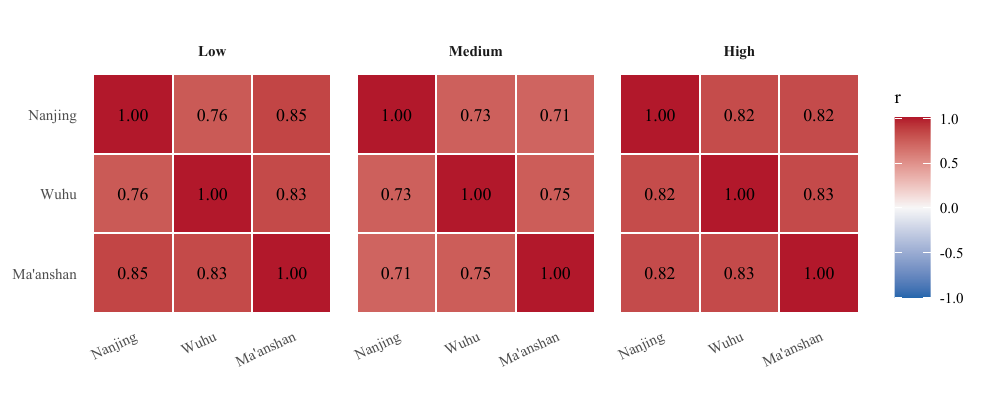}
\caption{Smoothing-weighted marginal cross-city correlation matrices for the low, medium, and high fitted states.}
\label{fig:empcorrelation}
\end{figure}

The pairwise sample correlations of the annual ozone series range from 0.917 to 0.956, reflecting strong overall synchronization across the three cities. The state-specific marginal correlation matrices reveal additional heterogeneity in regional dependence (\cref{fig:empcorrelation}). Estimated correlations range from 0.761 to 0.851 in the low regime, from 0.713 to 0.745 in the medium regime, and from 0.821 to 0.828 in the high regime. In particular, the medium regime exhibits the weakest cross-city correlations, while the high regime combines elevated concentration levels, substantial temporal persistence, and strong positive cross-city dependence.

Together with the estimated regression coefficients and transition probabilities, these marginal correlation summaries provide a comprehensive statistical characterization of regional ozone dynamics, revealing heterogeneous pollutant associations, temporal persistence, and coordinated cross-city variation across latent regimes.

\FloatBarrier
\section{Discussion}\label{sec:discussion}

This study develops a hidden Markov MPLN regression framework for jointly modeling overdispersion, temporal regime dynamics, contemporaneous dependence, and heterogeneous covariate associations in multi-site count time series. By incorporating state- and response-specific regression coefficients into the Poisson intensity structure, the proposed model extends latent regime analysis beyond marginal response levels and dependence structures to the characterization of heterogeneous regression relationships. The resulting conditional moment structure naturally accommodates covariate-dependent means, variances, and covariances.

The structured variational EM algorithm provides a tractable approach to joint estimation of regression coefficients, latent Gaussian parameters, and state-transition probabilities while preserving the Markov dependence of the latent state sequence. The simulation results demonstrate accurate parameter recovery, with increasing series length improving the estimation of regression relationships, transition probabilities, and latent dependence parameters. The consistent recovery of the generating number of states by the ELBO-based BIC further supports its practical utility for model selection.

The comparative simulations highlight the advantages of the proposed multivariate emission structure, particularly under weak mean separation and strongly positive latent correlations. The progressive improvements across the Gaussian regression specifications illustrate the contributions of exponential conditional means and covariate-dependent covariance structures. The comparison with G3 further highlights the potential value of distributional information beyond the first two conditional moment functions, together with the associated inference procedures. Controlled dependence-separation experiments demonstrate that state-specific contemporaneous dependence provides an additional source of information for latent state recovery even when conditional univariate marginal distributions coincide. These findings illustrate the complementary roles of regression structure, multivariate dependence, and temporal dynamics in state inference.

The regional ozone application demonstrates the interpretability of the proposed framework through the joint characterization of concentration levels, temporal persistence, pollutant associations, and cross-city dependence. In particular, the state-specific regression estimates reveal pronounced heterogeneity in the ozone--NO$_2$ relationship and additional differences in particulate matter associations across regimes. These patterns may be considered in the context of complex and nonlinear atmospheric processes \citep{Sillman1999,MonksEtAl2015,ZhangEtAl2025}. The high regime exhibits the greatest temporal persistence, whereas the medium regime shows the weakest cross-city correlations. By integrating heterogeneous regression relationships with temporal and dependence summaries, the proposed methodology provides complementary statistical information for regional air-quality assessment.

The proposed framework offers several promising directions for further research. Investigation of identifiability, large-sample properties, and variational model-selection criteria would further strengthen its statistical foundation \citep{AlexandrovichEtAl2016,DoucEtAl2011,WestlingMcCormick2019}. Structured or low-rank covariance parameterizations could facilitate extensions to higher-dimensional responses \citep{PayneEtAl2025}. In environmental applications, incorporating meteorological covariates and richer temporal dependence structures, including those induced by overlapping observation windows, could further enrich the characterization of regional pollution dynamics. The hierarchical formulation also provides a natural basis for extensions to continuous responses and covariate-dependent regime transitions.

\bibliographystyle{elsarticle-harv}
\bibliography{references}

\appendix

\section{Parameter estimation for competing models}
\label{app:competing_models}

This appendix describes the estimation procedures for the negative binomial (NB) and Gaussian hidden Markov regression models considered in Section~\ref{subsec:sim_comparison}. All four competing models retain the same first-order Markov structure as the proposed HMM-MPLN model, but differ in their emission distributions and the corresponding parameter updates.

\subsection{Common estimation framework}

Let $f_k(\bm y_t\mid\bm X_t;\bm\vartheta_k)$ denote the state-specific emission mass or density function, where $\bm\vartheta_k$ collects the emission parameters for state $k$. Unlike the MPLN emission probabilities, the emission functions of the competing models can be evaluated directly. Parameter estimation is therefore performed using likelihood-based expectation-maximization (EM) procedures and their blockwise extensions \citep{DempsterEtAl1977,MengRubin1993}.

At each iteration, the E-step evaluates the state-specific emission functions and applies the scaled forward--backward recursions to obtain the smoothing probabilities
\[
\tau_{tk}=\Pr(C_t=k\mid\bm y_{1:T},\bm X_{1:T}),
\qquad
\xi_{t,k\ell}=\Pr(C_{t-1}=k,C_t=\ell\mid\bm y_{1:T},\bm X_{1:T}).
\]
The initial-state probabilities and transition probabilities are updated as
\[
\pi_k^{\mathrm{new}}=\tau_{1k},
\qquad
a_{k\ell}^{\mathrm{new}}
=
\frac{\sum_{t=2}^{T}\xi_{t,k\ell}}
{\sum_{t=2}^{T}\sum_{s=1}^{K}\xi_{t,ks}}.
\]

The emission parameters are updated by increasing the state-specific weighted log-likelihood
\begin{equation}
Q_k(\bm\vartheta_k)
=
\sum_{t=1}^{T}\tau_{tk}
\log f_k(\bm y_t\mid\bm X_t;\bm\vartheta_k).
\label{eq:app_weighted_likelihood}
\end{equation}
The model-specific updates are described below.

\subsection{Negative binomial hidden Markov regression}

Markov-switching negative binomial regression provides a flexible framework for modelling overdispersed count responses under recurring latent regimes \citep{MalyshkinaEtAl2009}. In the NB specification considered here, the response components are conditionally independent given the state and covariates:
\[
Y_{tj}\mid C_t=k,\bm x_{tj}
\sim \operatorname{NB}(\nu_{tjk},r_{kj}),
\]
where
\[
\nu_{tjk}
=
\exp(b_{kj}+\bm x_{tj}^{\top}\bm\gamma_{kj}),
\qquad
\operatorname{Var}(Y_{tj}\mid C_t=k,\bm x_{tj})
=
\nu_{tjk}+\frac{\nu_{tjk}^{2}}{r_{kj}}.
\]
Here $r_{kj}>0$ is the state- and response-specific size parameter.

The corresponding probability mass function is
\[
f_{\mathrm{NB}}(y;\nu,r)
=
\frac{\Gamma(y+r)}{\Gamma(r)\Gamma(y+1)}
\left(\frac{r}{r+\nu}\right)^r
\left(\frac{\nu}{r+\nu}\right)^y.
\]

Conditional independence allows the emission objective to be separated across response components:
\[
Q_k^{\mathrm{NB}}
=
\sum_{j=1}^{d}\sum_{t=1}^{T}
\tau_{tk}
\log f_{\mathrm{NB}}(y_{tj};\nu_{tjk},r_{kj}).
\]

The emission parameters are estimated using an expectation conditional maximization (ECM) procedure \citep{MengRubin1993}. For each state-response pair $(k,j)$, the regression coefficients are first updated by fitting a weighted negative binomial generalized linear model with the size parameter fixed. This update is performed using iteratively reweighted least squares (IRLS), with weights $\tau_{tk}$ \citep{Green1984,VenablesRipley2002}.

Holding the updated regression coefficients fixed, the size parameter is subsequently updated through one-dimensional numerical optimization:
\[
\widehat r_{kj}
=
\exp\left\{
\underset{u\in[-7,12]}{\arg\max}
\sum_{t=1}^{T}
\tau_{tk}
\log f_{\mathrm{NB}}(y_{tj};\nu_{tjk},e^u)
\right\}.
\]
The previous parameter value is retained whenever a proposed update decreases the weighted log-likelihood.

\subsection{Gaussian hidden Markov regression with linear means (G1)}

Gaussian-linear hidden Markov models allow regression relationships and covariance structures to vary across latent states \citep{VidaurreEtAl2025}. The G1 specification assumes
\[
\bm Y_t\mid C_t=k,\bm X_t
\sim N_d(\bm\nu_{tk},\bm\Omega_k),
\qquad
\nu_{tjk}=b_{kj}+\bm x_{tj}^{\top}\bm\gamma_{kj}.
\]

Let $\widetilde{\bm x}_{tj}=(1,\bm x_{tj}^{\top})^{\top}$ and $\bm\theta_{kj}=(b_{kj},\bm\gamma_{kj}^{\top})^{\top}$. Collect the regression coefficients into $\bm\theta_k=(\bm\theta_{k1}^{\top},\ldots,\bm\theta_{kd}^{\top})^{\top}$ and define the block-diagonal design matrix
\[
\bm W_t
=
\operatorname{blockdiag}
\left(
\widetilde{\bm x}_{t1}^{\top},
\ldots,
\widetilde{\bm x}_{td}^{\top}
\right).
\]
The conditional mean vector can then be written as $\bm\nu_{tk}=\bm W_t\bm\theta_k$.

Ignoring constants, the weighted Gaussian log-likelihood for state $k$ is
\[
Q_k^{\mathrm{G1}}
=
-\frac{1}{2}
\sum_{t=1}^{T}\tau_{tk}
\left[
\log|\bm\Omega_k|
+
(\bm y_t-\bm W_t\bm\theta_k)^{\top}
\bm\Omega_k^{-1}
(\bm y_t-\bm W_t\bm\theta_k)
\right].
\]

Conditional on the current covariance matrix, the regression coefficients are updated jointly using weighted generalized least squares:
\begin{equation}
\bm\theta_k^{\mathrm{new}}
=
\left(
\sum_{t=1}^{T}
\tau_{tk}\bm W_t^{\top}\bm\Omega_k^{-1}\bm W_t
\right)^{-1}
\left(
\sum_{t=1}^{T}
\tau_{tk}\bm W_t^{\top}\bm\Omega_k^{-1}\bm y_t
\right).
\label{eq:app_g1_gls}
\end{equation}

The covariance matrix is subsequently updated using the weighted residual covariance:
\begin{equation}
\bm\Omega_k^{\mathrm{new}}
=
\frac{
\sum_{t=1}^{T}\tau_{tk}
(\bm y_t-\bm\nu_{tk}^{\mathrm{new}})
(\bm y_t-\bm\nu_{tk}^{\mathrm{new}})^{\top}
}{
\sum_{t=1}^{T}\tau_{tk}
}.
\label{eq:app_gaussian_covariance}
\end{equation}
A small eigenvalue floor is imposed to maintain positive definiteness. Alternating these two conditional updates constitutes an ECM procedure.

\subsection{Gaussian hidden Markov regression with exponential means (G2)}

The G2 specification retains the Gaussian emission distribution and state-specific constant covariance matrices of G1, while replacing the linear conditional means with exponential means:
\[
\bm Y_t\mid C_t=k,\bm X_t
\sim N_d(\bm\nu_{tk},\bm\Omega_k),
\qquad
\bm\nu_{tk}=\exp(\bm W_t\bm\theta_k),
\]
where the exponential function is applied elementwise.

Conditional on $\bm\Omega_k$, estimation of the regression coefficients is equivalent to minimising the weighted nonlinear least-squares objective
\[
F_k(\bm\theta_k)
=
\frac{1}{2}
\sum_{t=1}^{T}\tau_{tk}
(\bm y_t-\bm\nu_{tk})^{\top}
\bm\Omega_k^{-1}
(\bm y_t-\bm\nu_{tk}).
\]

The Jacobian of the conditional mean vector is
\[
\bm J_{tk}
=
\frac{\partial\bm\nu_{tk}}{\partial\bm\theta_k^{\top}}
=
\operatorname{Diag}(\bm\nu_{tk})\bm W_t.
\]

A Gauss--Newton direction is obtained by solving
\begin{equation}
\left(
\sum_{t=1}^{T}\tau_{tk}
\bm J_{tk}^{\top}\bm\Omega_k^{-1}\bm J_{tk}
\right)
\bm\Delta_k
=
\sum_{t=1}^{T}\tau_{tk}
\bm J_{tk}^{\top}\bm\Omega_k^{-1}
(\bm y_t-\bm\nu_{tk}).
\label{eq:app_g2_gauss_newton}
\end{equation}

The regression coefficients are updated as
\[
\bm\theta_k^{\mathrm{new}}
=
\bm\theta_k+\rho\bm\Delta_k,
\]
where $\rho\in\{1,2^{-1},2^{-2},\ldots\}$ is selected by an Armijo backtracking line search to ensure a decrease in the objective function. Numerical regularisation is applied when the Gauss--Newton system is ill-conditioned \citep{NocedalWright2006}.

After updating the regression coefficients, the covariance matrix is updated according to Equation~\eqref{eq:app_gaussian_covariance}, with the same positive-definiteness constraint as in G1. Since the regression block is updated through a finite number of descent steps, the resulting procedure is a generalised EM algorithm.

\subsection{Gaussian hidden Markov regression with covariate-dependent covariance (G3)}

Covariance regression provides a general framework for allowing multivariate dependence structures to vary with observed covariates \citep{HoffNiu2012}. To examine the contribution of the conditional moment structure of the proposed MPLN model, we construct G3 as a Gaussian emission model whose first two conditional moment functions follow those of the MPLN distribution \citep{AitchisonHo1989}:
\[
\bm Y_t\mid C_t=k,\bm X_t
\sim N_d(\bm\nu_{tk},\bm\Omega_{tk}),
\qquad
\bm\nu_{tk}=\exp(\bm W_t\bm\theta_k),
\]
with
\[
\bm\Omega_{tk}
=
\bm D_{tk}
+
\bm D_{tk}
\left[\exp(H_{k,ij})-1\right]_{i,j=1}^{d}
\bm D_{tk},
\qquad
\bm D_{tk}=\operatorname{Diag}(\bm\nu_{tk}).
\]

Here $\bm H_k$ is a state-specific symmetric positive-definite parameter matrix. To maintain positive definiteness during numerical optimisation, we use the Cholesky parameterisation
\[
\bm H_k=\bm L_k\bm L_k^{\top},
\]
where $\bm L_k$ is lower triangular with positive diagonal entries. For $d=3$, this parameterisation takes the form
\[
\bm L_k=
\begin{pmatrix}
\exp(u_{k1})&0&0\\
u_{k2}&\exp(u_{k3})&0\\
u_{k4}&u_{k5}&\exp(u_{k6})
\end{pmatrix},
\]
where $\bm u_k=(u_{k1},\ldots,u_{k6})^{\top}$ is an unconstrained real-valued parameter vector.

The weighted Gaussian log-likelihood is
\begin{equation}
Q_k^{\mathrm{G3}}
=
-\frac{1}{2}
\sum_{t=1}^{T}\tau_{tk}
\left[
\log|\bm\Omega_{tk}|
+
(\bm y_t-\bm\nu_{tk})^{\top}
\bm\Omega_{tk}^{-1}
(\bm y_t-\bm\nu_{tk})
\right],
\label{eq:app_g3_objective}
\end{equation}
up to an additive constant.

Unlike G2, the covariance matrix in G3 depends on the regression coefficients through $\bm\nu_{tk}$. Consequently, the regression and covariance parameters are updated through alternating numerical optimisation of Equation~\eqref{eq:app_g3_objective}. The first block updates $\bm\theta_k$ with $\bm u_k$ fixed, while the second block updates $\bm u_k$ with $\bm\theta_k$ fixed.

Both parameter blocks are optimised using the Broyden--Fletcher--Goldfarb--Shanno (BFGS) quasi-Newton algorithm with analytical gradients \citep{NocedalWright2006}. For the regression block, the gradient accounts for the dependence of both the conditional mean and covariance matrix on the regression coefficients. For the covariance block, differentiation is performed through the Cholesky parameterisation. Proposed updates are accepted only if they do not decrease the weighted log-likelihood; a backtracked gradient step is used when the quasi-Newton update fails to provide an acceptable solution.

For numerical stability, the Gaussian covariance matrix is evaluated in its scaled form
\[
\bm\Omega_{tk}
=
\bm D_{tk}
\left\{
\left[\exp(H_{k,ij})-1\right]_{i,j=1}^{d}
+
\bm D_{tk}^{-1}
\right\}
\bm D_{tk}.
\]
The resulting blockwise optimisation procedure constitutes a generalised EM algorithm.

The parameters of G3 are estimated independently of the MPLN model. In particular, $\bm H_k$ is not fixed at the generating covariance matrix or at the corresponding MPLN estimate.

\subsection{Initialisation, convergence and state decoding}

All competing models are fitted using five random initialisations based on soft state assignments obtained from $K$-means clustering of the component-averaged log-transformed responses. Initial transition probabilities and emission parameters are perturbed across starts. For G2 and G3, weighted regressions of $\log(y_{tj}+0.5)$ provide initial regression coefficients; subsequent optimisation is performed on the original response scale.

For G1 and G2, the eigenvalue floor for the covariance matrices is set to
\[
\epsilon_{\Omega}
=
10^{-6}
\max\left\{
1,\frac{1}{d}\sum_{j=1}^{d}
\widehat{\operatorname{Var}}(Y_{\cdot j})
\right\}.
\]
For G2, a maximum of 15 inner Gauss--Newton iterations is used for each regression update. For G3, each BFGS block is allowed a maximum of 35 iterations.

Let $\ell^{(h)}$ denote the observed-data log-likelihood at outer iteration $h$. Convergence is assessed using
\[
\left|\ell^{(h)}-\ell^{(h-1)}\right|
\leq
0.01+10^{-7}\max\{1,|\ell^{(h-1)}|\}
\]
for three consecutive iterations, subject to a maximum of 150 outer iterations. For G3, convergence additionally requires the maximum absolute emission-parameter gradient, evaluated using state-normalised smoothing weights, to be no greater than $10^{-3}$.

For each model, the valid fit attaining the largest observed-data log-likelihood is retained. The hidden state sequence is then decoded using the Viterbi algorithm \citep{Viterbi1967,Rabiner1989}, and the estimated states are relabelled according to their smoothing-weighted marginal response means, consistently with the procedure used for the proposed HMM-MPLN model.

%


\end{document}